\documentclass[11pt]{article}
\usepackage[margin=1in]{geometry}
\usepackage{amsmath,amssymb,amsthm}
\usepackage{microtype}
\usepackage{enumitem}
\setlist[itemize]{label=$\bullet$}
\usepackage{xcolor}
\usepackage{authblk}

\usepackage{tikz}
\usepackage[colorlinks=true,linkcolor=blue!50!black,citecolor=blue!50!black,urlcolor=blue!50!black]{hyperref}

\newtheorem{theorem}{Theorem}[section]
\newtheorem{lemma}[theorem]{Lemma}
\newtheorem{observation}[theorem]{Observation}
\newtheorem{corollary}[theorem]{Corollary}
\newtheorem{definition}[theorem]{Definition}
\newtheorem{remark}[theorem]{Remark}

\newcommand{\RCH}{\mathrm{RCH}}
\newcommand{\Area}{\mathrm{Area}}
\newcommand{\rank}{\mathrm{rank}}
\newcommand{\acc}{\mathrm{acc}}
\newcommand{\cl}{\mathrm{cl}}
\newcommand{\R}{\mathbb{R}}
\newcommand{\pr}{\prec'}
\newcommand{\preq}{\preceq'}
\newcommand{\Tr}{\mathcal{T}}
\newcommand{\inter}{\operatorname{int}}

\title{Near-Quadratic Algorithms for Maximum Rectilinear Convex Subsets}
\author[a]{Jos\'e Fern\'andez Goycoolea\thanks{Email: \texttt{jose.fernandezg@umag.cl}. ORCID: 0000-0001-5349-4348.}}
\author[b]{Luis H. Herrera\thanks{Email: \texttt{luis.herrerab@utem.cl}. ORCID: 0000-0001-7338-7611.}}
\author[c]{Pablo P\'erez-Lantero\thanks{Email: \texttt{pablo.perez.l@usach.cl}. ORCID: 0000-0002-8703-8970.}}
\author[d]{Carlos Seara\thanks{Corresponding author. Email: \texttt{carlos.seara@upc.edu}. ORCID: 0000-0002-0095-1725.}}
\affil[a]{Departamento de Matem\'atica y F\'isica, Universidad de Magallanes, Punta Arenas, Chile}
\affil[b]{Departamento de Inform\'atica y Computaci\'on, Universidad Tecnol\'ogica Metropolitana, Santiago, Chile}
\affil[c]{Departamento de Matem\'atica y Ciencia de la Computaci\'on, Universidad de Santiago de Chile, Chile}
\affil[d]{Departament de Matem\`atiques, Universitat Polit\`ecnica de Catalunya, Barcelona, Spain}
\date{}

\begin{document}
\maketitle

\begin{abstract}
Let $P$ be a set of $n$ points in the plane in general position. We consider three problems on the rectilinear convex hull. In the \textsf{MaxWeightRCH} problem, each point of $P$ has a positive or negative weight, and we look for a subset $S$ of $P$ such that the total weight of the points of $P$ in the rectilinear convex hull of $S$ is maximum. In the \textsf{MaxEmptyRCH} and \textsf{MaxAreaRCH} problems, we look for a subset $S$ of $P$ such that the interior of the rectilinear convex hull of $S$ contains no point of $P$, and such that the size or the area of this hull, respectively, is maximum. Gonz\'alez-Aguilar et al.\ solved the three problems in $O(n^3)$ time and $O(n^2)$ space.

In this paper, we solve \textsf{MaxWeightRCH} in $O(n^2\log^2 n)$ time, \textsf{MaxEmptyRCH} in $O(n^2\log n)$ time, and \textsf{MaxAreaRCH} in $O(n^2\log^4 n)$ time. All our algorithms use $O(n^2)$ space. We use the same recurrences as Gonz\'alez-Aguilar et al., but we evaluate them in a different way, with a divide-and-conquer on the $x$-order of $P$. Our main observation is simple. If two groups of points are consecutive in the $x$-order, then the weight and the emptiness of the rectangles that we need depend on the other points only through a rank.

\end{abstract}

\section{Introduction}

Let $P$ be a set of $n$ points in the plane in general position, that is, no two points of $P$ have the same $x$-coordinate or the same $y$-coordinate. A \emph{quadrant} of the plane is the intersection of two open half-planes whose supporting lines are parallel to the $x$- and $y$-axes. We say that a quadrant $Q$ is \emph{$P$-free} if $Q$ contains no point of $P$. The \emph{rectilinear convex hull} of $P$, defined by Ottmann, Soisalon-Soininen and Wood~\cite{OSW84}, is the set
\[
\RCH(P) = \R^2 \setminus \bigcup_{Q \text{ is } P\text{-free}} Q .
\]
The rectilinear convex hull of a point set can be disconnected, and some of its connected components can be single points~\cite{GA21}.

Optimization problems on convex hulls of point sets have a long history. Chv\'atal and Klincsek~\cite{CK80} found a largest convex subset of $n$ points, that is, a subset whose convex hull has the maximum number of vertices, in $O(n^3)$ time. Avis and Rappaport~\cite{AR85} found a largest empty convex subset, and Bautista-Santiago et al.~\cite{BS11} found optimal islands, also in $O(n^3)$ time. Gonz\'alez-Aguilar et al.~\cite{GA21} gave $O(n^3)$-time and $O(n^2)$-space algorithms that compute rectilinear convex hulls with the maximum number of points on the boundary, also under the condition that the interior contains no point of $P$, empty ones of maximum area, and ones of maximum total weight, where every point has one weight, positive or negative. Their dynamic programs use triple staircases in order to handle partial hulls that are disconnected or pinched. Thus, for both the convex hull and the rectilinear convex hull, the known algorithms for these problems take cubic time. In three dimensions, P\'erez-Lantero, Seara, and Urrutia~\cite{PSU24} studied the combinatorial structure of rectilinear convex hulls and how to construct them.

Recently, in a companion paper~\cite{FHPS26}, we gave an algorithm that finds a maximum rectilinear convex subset, that is, a rectilinear convex hull with the maximum number of points on the boundary, in $O(n^2\log n)$ time and $O(n^2)$ space. That algorithm is a sweep that selects the vertices of the hull from left to right, in three phases, and its analysis uses the fact that, in that problem, a point never gains by lying outside the hull instead of in its interior. This is not the case in the other three problems of~\cite{GA21}: in the weighted problem, a point with a negative weight should lie outside the hull, and in the two empty problems, no point of $P$ may lie in the interior of the hull. To our knowledge, no subcubic algorithm was known for these three problems. In this paper, we consider them. They are the following.
\begin{itemize}[leftmargin=*]
\item \textsf{MaxWeightRCH}: Each point $p$ of $P$ has a positive or negative weight $w(p)$. Find a subset $S$ of $P$ that maximizes the total weight of the points of $P$ in $\RCH(S)$.
\item \textsf{MaxEmptyRCH}: Find a subset $S$ of $P$ such that the interior of $\RCH(S)$ contains no point of $P$ and the size of $\RCH(S)$ is maximum. The size of $\RCH(S)$ is the number of extremal points of $S$ (see Section~\ref{sec:notation}).
\item \textsf{MaxAreaRCH}: Find a subset $S$ of $P$ such that the interior of $\RCH(S)$ contains no point of $P$ and the area of $\RCH(S)$ is maximum.
\end{itemize}


\paragraph{Our results.} The following theorem summarizes our results, which will be established separated in the next sections.

\begin{theorem}\label{thm:main}
Let $P$ be a set of $n$ points in the plane in general position. Then \textsf{MaxWeightRCH} can be solved in $O(n^2\log^2 n)$ time, \textsf{MaxEmptyRCH} can be solved in $O(n^2\log n)$ time, and \textsf{MaxAreaRCH} can be solved in $O(n^2\log^4 n)$ time. In the three cases, the algorithm uses $O(n^2)$ space and reports an optimal subset $S$.
\end{theorem}

\paragraph{Relevance.} To our knowledge, Theorem~\ref{thm:main} gives the first subcubic algorithms for \textsf{MaxWeightRCH}, \textsf{MaxEmptyRCH} and \textsf{MaxAreaRCH}. Together with the above mentioned result in~\cite{FHPS26}, it shows that the four problems on rectilinear convex hulls of~\cite{GA21} can be solved in near-quadratic time. This contrasts with the usual convex hull. For the largest convex subset, the largest empty convex subset and optimal islands, the best known algorithms still take cubic time~\cite{CK80,AR85,BS11}, and whether cubic time is necessary for the largest convex subset is an open question~\cite{DKMM23}.

The reason for this difference is in the structure of the dynamic programs. In the algorithms of~\cite{CK80,AR85,BS11}, the next vertex of a convex chain depends on the last edge of the chain. Hence these dynamic programs have a quadratic number of states for each choice of an anchor vertex, and a cubic number of states in total. In the algorithms of~\cite{GA21}, the next vertex of a staircase only depends on the last vertex. Hence there are $O(n^2)$ states, and the cubic time comes from the transitions: each state takes a maximum over $O(n)$ other states. Our technique speeds up these transitions, but it does not reduce the number of states, so it does not seem to help in the convex case. We believe that it can be useful for other dynamic programs in which a transition adds the weight or the area of a rectangle bounded by lines through the input points, or asks that such a rectangle is empty.

\paragraph{Our approach.} The algorithms of~\cite{GA21} have three steps. In the first step, they compute optimal 2-staircases. In the second step, they compute optimal triple staircases, and they store their values in two tables $T$ and $T'$ of size $n\times n$. In the third step, they join a triple staircase of $T'$ and a triple staircase of $T$ along a 4-separator. Three parts of this computation take cubic time:
\begin{itemize}[leftmargin=*]
\item in the first step, every entry of the table $C$ of 2-staircases is a maximum over one more point of $P$,
\item in the second step, every entry of $T$ is a maximum over one more point of $P$, and
\item in the third step, for every pair of points, the algorithm takes a maximum over $O(n)$ other pairs.
\end{itemize}

We use the same recurrences as~\cite{GA21}. We only change the way in which we evaluate them. Consider a balanced binary tree whose leaves are the points of $P$ in $x$-order. Let $v$ be a node of this tree, and let $L$ and $R$ be the sets of points in its left and right subtrees. Note that if $q\in L$ and $r\in R$, then every point of $P$ with $x$-coordinate between $q_x$ and $r_x$ is in $L\cup R$. As a consequence, consider an open rectangle $(q_x,r_x)\times(h,H)$. Its weight, and also its emptiness, depend on $h$ and $H$ only through two numbers: the number of points of $L\cup R$ with $y$-coordinate at most $h$, and the number of points of $L\cup R$ with $y$-coordinate smaller than $H$. If $L\cup R$ has $m$ points, then each of these numbers takes only $O(m)$ different values. This lets us do the work at $v$ in $O(nm)$ time, up to logarithmic factors. Since the sets $L\cup R$ of the nodes at the same depth are disjoint, the total time is $O(n^2)$, up to logarithmic factors.

For the area, ranks are not enough, because the area of a rectangle is a product of coordinates. For the tables, we use upper envelopes of lines. For the third step, we use a segment tree, multidimensional divide-and-conquer~\cite{Ben80} and extreme-point queries on convex hulls in three dimensions~\cite{PH77,Kir83}.

Our model of computation is the real RAM. The paper is organized as follows. In Section~\ref{sec:notation}, we give the notation. In Section~\ref{sec:decomp}, we recall the recurrences of~\cite{GA21}, written in the form that we use. In Section~\ref{sec:tools}, we present our tools. In Sections~\ref{sec:weight}, \ref{sec:empty} and~\ref{sec:area}, we solve \textsf{MaxWeightRCH}, \textsf{MaxEmptyRCH} and \textsf{MaxAreaRCH}, respectively. We conclude in Section~\ref{sec:concl}.

\section{Notation and definitions}\label{sec:notation}

Given a point $p$ of the plane, let $p_x$ and $p_y$ be its $x$- and $y$-coordinates, respectively. For two points $p$ and $q$, we write $p\prec q$ if $p_x<q_x$ and $p_y<q_y$, and we write $p\pr q$ if $p_x<q_x$ and $p_y>q_y$. We write $p\preceq q$ if $p=q$ or $p\prec q$, and similarly
$p\preq q$ if $p=q$ or $p\pr q$.
We assume that the points of $P$ are sorted by $x$-coordinate and by $y$-coordinate. This task takes $O(n\log n)$ time.

\begin{figure}[t]
\centering
\begin{tikzpicture}[scale=0.55]
\draw[dashed] (-2.6,0)--(2.6,0); \draw[dashed] (0,-2.2)--(0,2.2);
\node at (1.4,1.2) {$Q_1(p)$}; \node at (-1.4,1.2) {$Q_2(p)$}; \node at (-1.4,-1.2) {$Q_3(p)$}; \node at (1.4,-1.2) {$Q_4(p)$};
\fill (0,0) circle (3pt); \node[below right] at (0,0) {$p$};
\end{tikzpicture}\hspace{1.5cm}
\begin{tikzpicture}[scale=0.55]
\fill[gray!22] (1,3) rectangle (1.5,3.6);
\fill[gray!22] (1,3.6) rectangle (1.5,4.2);
\fill[gray!22] (1.5,1.8) rectangle (2,2.5);
\fill[gray!22] (1.5,2.5) rectangle (2,3);
\fill[gray!22] (1.5,3) rectangle (2,3.6);
\fill[gray!22] (1.5,3.6) rectangle (2,4.2);
\fill[gray!22] (2,1.8) rectangle (3,2.5);
\fill[gray!22] (2,2.5) rectangle (3,3);
\fill[gray!22] (2,3) rectangle (3,3.6);
\fill[gray!22] (2,3.6) rectangle (3,4.2);
\fill[gray!22] (2,4.2) rectangle (3,5);
\fill[gray!22] (3,1) rectangle (4,1.6);
\fill[gray!22] (3,1.6) rectangle (4,1.8);
\fill[gray!22] (3,1.8) rectangle (4,2.5);
\fill[gray!22] (3,2.5) rectangle (4,3);
\fill[gray!22] (3,3) rectangle (4,3.6);
\fill[gray!22] (3,3.6) rectangle (4,4.2);
\fill[gray!22] (3,4.2) rectangle (4,5);
\fill[gray!22] (4,1) rectangle (5,1.6);
\fill[gray!22] (4,1.6) rectangle (5,1.8);
\fill[gray!22] (4,1.8) rectangle (5,2.5);
\fill[gray!22] (4,2.5) rectangle (5,3);
\fill[gray!22] (4,3) rectangle (5,3.6);
\fill[gray!22] (5,0.8) rectangle (6,1);
\fill[gray!22] (5,1) rectangle (6,1.6);
\fill[gray!22] (5,1.6) rectangle (6,1.8);
\fill[gray!22] (5,1.8) rectangle (6,2.5);
\fill[gray!22] (5,2.5) rectangle (6,3);
\fill[gray!22] (5,3) rectangle (6,3.6);
\fill[gray!22] (6,0.8) rectangle (7,1);
\fill[gray!22] (6,1) rectangle (7,1.6);
\fill[gray!22] (6,1.6) rectangle (7,1.8);
\fill[gray!22] (6,1.8) rectangle (7,2.5);
\fill[gray!22] (7,1.6) rectangle (8,1.8);
\fill[gray!22] (7,1.8) rectangle (8,2.5);
\draw[thick] (2,5)--(2,6);
\draw[thick] (5,0)--(5,0.8);
\draw[thick] (8,2.5)--(9,2.5);
\draw[thick] (0,3)--(1,3);
\draw[thick] (2,1.8)--(3,1.8);
\draw[thick] (3,1.6)--(3,1.8);
\draw[thick] (8,1.6)--(8,1.8);
\draw[thick] (7,1.6)--(8,1.6);
\draw[thick] (1,3)--(1,3.6);
\draw[thick] (1,3)--(1.5,3);
\draw[thick] (1.5,2.5)--(1.5,3);
\draw[thick] (6,2.5)--(7,2.5);
\draw[thick] (7,0.8)--(7,1);
\draw[thick] (6,0.8)--(7,0.8);
\draw[thick] (6,2.5)--(6,3);
\draw[thick] (3,1)--(3,1.6);
\draw[thick] (3,1)--(4,1);
\draw[thick] (4,3.6)--(5,3.6);
\draw[thick] (4,4.2)--(4,5);
\draw[thick] (3,5)--(4,5);
\draw[thick] (1.5,1.8)--(1.5,2.5);
\draw[thick] (1.5,1.8)--(2,1.8);
\draw[thick] (1.5,4.2)--(2,4.2);
\draw[thick] (5,0.8)--(5,1);
\draw[thick] (5,0.8)--(6,0.8);
\draw[thick] (4,3.6)--(4,4.2);
\draw[thick] (4,1)--(5,1);
\draw[thick] (2,4.2)--(2,5);
\draw[thick] (2,5)--(3,5);
\draw[thick] (8,1.8)--(8,2.5);
\draw[thick] (7,2.5)--(8,2.5);
\draw[thick] (1,3.6)--(1,4.2);
\draw[thick] (1,4.2)--(1.5,4.2);
\draw[thick] (7,1)--(7,1.6);
\draw[thick] (6,3)--(6,3.6);
\draw[thick] (5,3.6)--(6,3.6);
\fill (0,3) circle (3pt);
\fill (1,4.2) circle (3pt);
\fill (2,6) circle (3pt);
\fill (4,5) circle (3pt);
\fill (6,3.6) circle (3pt);
\fill (9,2.5) circle (3pt);
\fill (1.5,1.8) circle (3pt);
\fill (3,1) circle (3pt);
\fill (5,0) circle (3pt);
\fill (7,0.8) circle (3pt);
\fill (8,1.6) circle (3pt);
\fill[white] (3.5,3.2) circle (3pt); \draw (3.5,3.2) circle (3pt);
\fill[white] (5.4,2.4) circle (3pt); \draw (5.4,2.4) circle (3pt);
\fill[white] (2.5,0.3) circle (3pt); \draw (2.5,0.3) circle (3pt);
\fill[white] (7.5,4.6) circle (3pt); \draw (7.5,4.6) circle (3pt);
\fill[white] (0.6,5.4) circle (3pt); \draw (0.6,5.4) circle (3pt);
\node[left] at (0,3) {$a$}; \node[above] at (2,6) {$d$}; \node[right] at (9,2.5) {$c$}; \node[right] at (5,0) {$b$};
\draw[dotted] (2,6)--(2,-0.6); \draw[dotted] (5,0)--(5,-0.6); \node[below] at (2,-0.6) {$d_x$}; \node[below] at (5,-0.6) {$b_x$};
\end{tikzpicture}
\caption{Left: the four open quadrants of a point $p$. Right: a set $S$ (black points), its rectilinear convex hull $\RCH(S)$ (gray, with its boundary in thick lines), and some points of $P\setminus S$ (white). The points $a$, $b$, $c$ and $d$ are the leftmost, bottommost, rightmost and topmost points of $S$. Since $d_x<b_x$, $\RCH(S)$ is vertically separable.}
\label{fig:notation}
\end{figure}
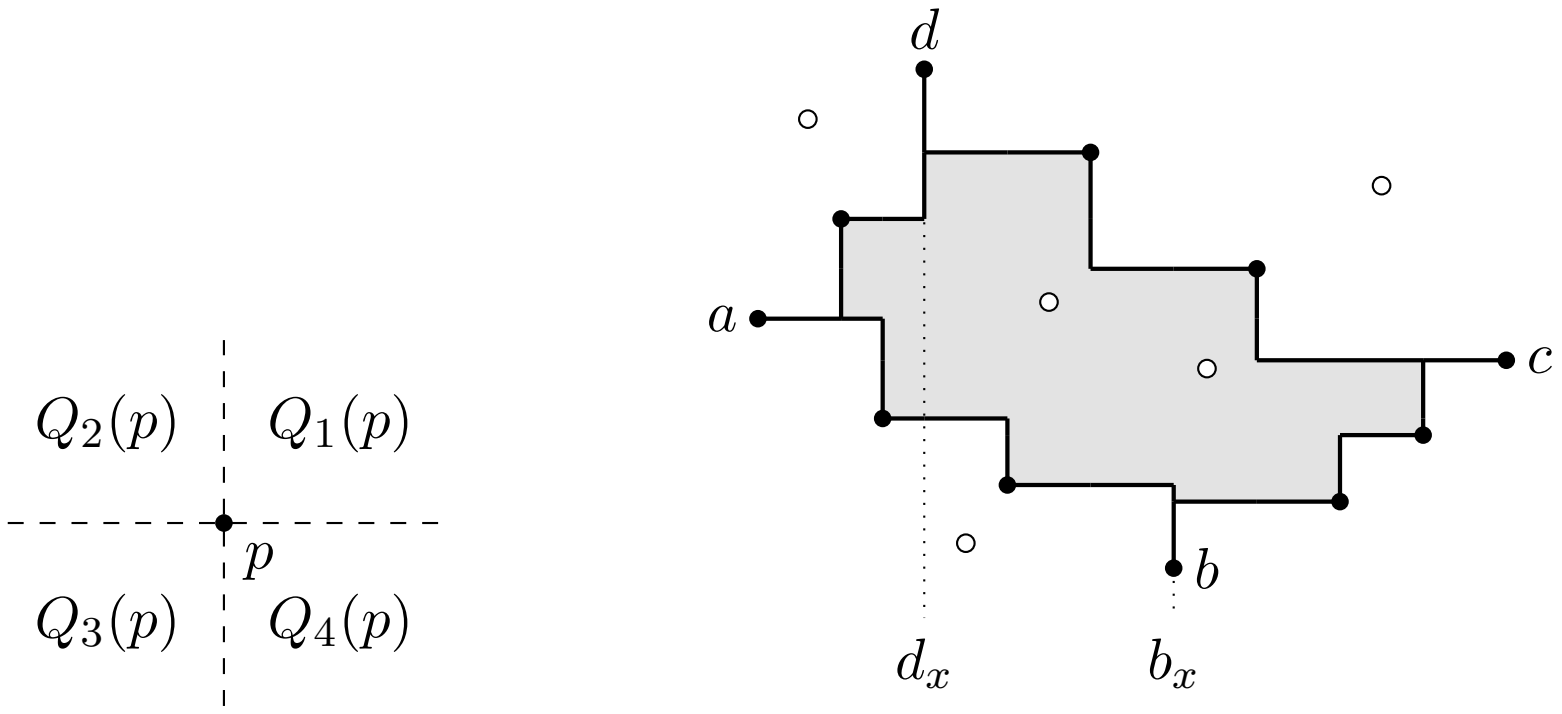

Every point $p\in \R^2$ defines the following four open quadrants: $Q_1(p)=\{t\in \R^2 : p\prec t\}$, $Q_2(p)=\{t\in \R^2 : t\pr p\}$, $Q_3(p)=\{t\in \R^2  : t\prec p\}$ and $Q_4(p)=\{t\in \R^2 : p\pr t\}$, see Figure~\ref{fig:notation} Left. Given a point set $S$ and $i\in\{1,2,3,4\}$, let $M_i(S)$ be the union of the closures of the quadrants $Q_i(p)$, $p\in S$. Then $\RCH(S)=M_1(S)\cap M_2(S)\cap M_3(S)\cap M_4(S)$~\cite[Definition~2.5]{GA21}.

We say that a point $p\in S$ is \emph{$i$-extremal} if $Q_{i+2}(p)$ contains no point of $S$, where $i+2$ is taken modulo~4. Since the set $P$ is in general position, these are the points of $S$ on the boundary of $M_i(S)$~\cite[Definition~2.3]{GA21}. Note that if we sort $S$ by $x$-coordinate, then the 1-extremal points are the strict prefix minima of the $y$-coordinate, and the 3-extremal points are the strict suffix maxima. Note also that $M_i(S)$ only depends on the $i$-extremal points of $S$. We say that $S$ is \emph{extremal} if each point of $S$ is $i$-extremal for some $i$. If we replace $S$ by the set of its extremal points, then $\RCH(S)$ does not change. Figure~\ref{fig:notation} Right shows an example.

The following observation is a direct consequence of the definition of the rectilinear convex hull of Ottmann, Soisalon-Soininen and Wood~\cite{OSW84}, written with the sets $M_i(S)$ as in~\cite{GA21}.

\begin{observation}\label{obs:interior}
Let $S\subseteq P$ and $t\in P$. Then $t$ is in the interior of $\RCH(S)$ if and only if each of the four quadrants $Q_1(t)$, $Q_2(t)$, $Q_3(t)$ and $Q_4(t)$ contains a point of $S$.
\end{observation}

By Observation~\ref{obs:interior}, if the interior of $\RCH(S)$ contains no point of $P$, then $S$ is extremal. In this case, the size of $\RCH(S)$, which is the number of extremal points of $S$~\cite[Definition~2.7]{GA21}, is equal to $|S|$.

Given two points $u$ and $v$, let
\[
B(u,v)=\bigl(\min\{u_x,v_x\},\max\{u_x,v_x\}\bigr)\times\bigl(\min\{u_y,v_y\},\max\{u_y,v_y\}\bigr)
\]
be the open axis-aligned rectangle with opposite corners $u$ and $v$, and let $P(u,v)=P\cap B(u,v)$. Note that $B(p,p)=\emptyset$, so $P(p,p)=\emptyset$. In~\cite[Definition~2.9]{GA21}, $B(u,u)$ is defined as the point $u$.

Many conditions in this paper say that some region contains no point of $P$. Given a set $X\subseteq\R^2$, let $\Phi(X)$ denote the condition $P\cap X=\emptyset$, and let $\overline{X}$ and $\inter(X)$ denote the closure and the interior of $X$, respectively. For example, $\Phi(B(p,q))$ means that $P(p,q)=\emptyset$, and $\Phi(\inter(\RCH(S)))$ means that the interior of $\RCH(S)$ contains no point of $P$.

Given a point set $S$, let $a$, $b$, $c$ and $d$ be the leftmost, bottommost, rightmost and topmost points of $S$. We say that $\RCH(S)$ is \emph{vertically separable} if $d_x<b_x$ (see Figure~\ref{fig:notation}). This is equivalent to Definition~2.10 of~\cite{GA21}. Let $S'$ be the reflection of $S$ about the $x$-axis. The following lemma is Lemma~2.11 of~\cite{GA21}.

\begin{lemma}\label{lem:reflect}
For every $S\subseteq P$ with $|S|\ge 2$, either $\RCH(S)$ or $\RCH(S')$ is vertically separable.
\end{lemma}

\paragraph{Weights and prefix sums.} In \textsf{MaxWeightRCH}, every point $t$ of $P$ has a real weight $w(t)$. For a set $X\subseteq\R^2$, let
\[
W(X)=\sum_{t\in P\cap X}w(t)
\]
be the total weight of the points of $P$ in $X$. For two real numbers $x$ and $y$, let
\begin{equation}\label{eq:F}
F(x,y)=W\bigl((-\infty,x)\times(-\infty,y)\bigr).
\end{equation}
We compute $F(x,y)$ for every $x$-coordinate $x$ and every $y$-coordinate $y$ of a point of $P$. Using the grid of ranks~\cite{PS85}, this takes $O(n^2)$ time and space. Then the weight of a half-open rectangle $[x_1,x_2)\times[y_1,y_2)$ is
\[
W\bigl([x_1,x_2)\times[y_1,y_2)\bigr)=F(x_2,y_2)-F(x_1,y_2)-F(x_2,y_1)+F(x_1,y_1).
\]
Most of our rectangles are open. Since $P$ is in general position, if a side of a rectangle is on the line through a point $t$ of $P$, then $t$ is the only point of $P$ on that line. We use this fact many times to pass from open to half-open rectangles.


\section{Triple staircases and 4-separators}\label{sec:decomp}

In this section, we recall the decomposition of~\cite[Sections~3 and~4]{GA21} for the three problems. We write it in coordinates, because our algorithms need to know exactly which parts of the plane are counted. We follow the decompositions in~\cite[Sections~3 and~4]{GA21} and give the boundary and gluing arguments needed for our coordinate formulation. Figures~\ref{fig:cases} and~\ref{fig:separator} illustrate thes decompositions.

\subsection{Triple regions and recurrences}

Let $p,q\in P$ with $p\preceq q$.

\begin{definition}\label{def:adm}
We say that a set $A\subseteq P$ is \emph{admissible} for $(p,q)$ if $p,q\in A$ and every other point of $A$ is in $(p_x,\infty)\times(-\infty,q_y)$. The \emph{triple region} of $A$ is
\[
R(A)=\overline{Q_4((p_x,q_y))}\cap M_1(A)\cap M_2(A)\cap M_3(A).
\]

If, moreover, every point of $A$ other than $p$ and $q$ is in $B(p,q)$, then we say that $A$ is a \emph{staircase set} for $(p,q)$.
\end{definition}

The set $R(A)$ is the region of the triple 1-staircase of $A$ in~\cite{GA21} (see Figure 4 in~\cite{GA21}). If $A$ is a staircase set, $R(A)=[p_x,q_x]\times[p_y,q_y]\cap M_2(A)$, which is the region of the 2-staircase of $A$ in~\cite{GA21}.

Let $A$ be admissible for $(p,q)$. We define two special points of $A$. Let $\ell$ be the leftmost point of $A$ below the line $y=p_y$, if it exists. Let $u$ be the highest point of $A$ to the right of the line $x=q_x$, if it exists. The following lemma shows how $R(A)$ is obtained from a smaller region.

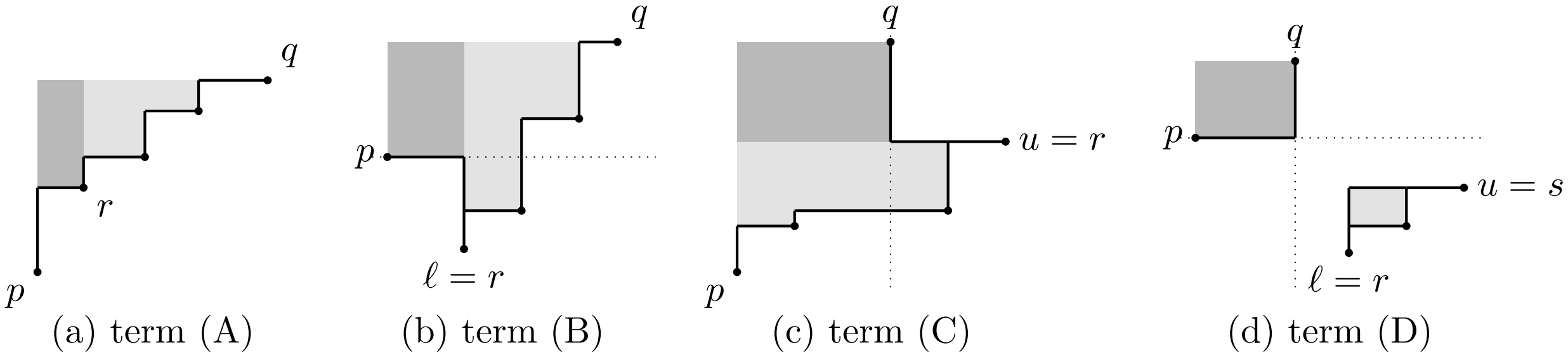
\begin{figure}[t]
\centering
\begin{tikzpicture}[scale=0.40]
\fill[gray!22] (1.2,3) rectangle (2.8,4.2);
\fill[gray!22] (1.2,4.2) rectangle (2.8,5);
\fill[gray!22] (2.8,4.2) rectangle (4.2,5);
\fill[gray!55] (0,2.2) rectangle (1.2,3);
\fill[gray!55] (0,3) rectangle (1.2,4.2);
\fill[gray!55] (0,4.2) rectangle (1.2,5);
\draw[thick] (0,0)--(0,2.2);
\draw[thick] (4.2,5)--(6,5);
\draw[thick] (1.2,2.2)--(1.2,3);
\draw[thick] (0,2.2)--(1.2,2.2);
\draw[thick] (2.8,3)--(2.8,4.2);
\draw[thick] (1.2,3)--(2.8,3);
\draw[thick] (4.2,4.2)--(4.2,5);
\draw[thick] (2.8,4.2)--(4.2,4.2);
\fill (0,0) circle (3pt);
\fill (1.2,2.2) circle (3pt);
\fill (2.8,3) circle (3pt);
\fill (4.2,4.2) circle (3pt);
\fill (6,5) circle (3pt);
\node[below left] at (0,0) {$p$};
\node[above right] at (6,5) {$q$};
\node[below right] at (1.2,2.2) {$r$};
\node at (3,-1.6) {(a) term~(A)};
\end{tikzpicture}\hfill\begin{tikzpicture}[scale=0.40]
\fill[gray!22] (2,1.6) rectangle (3.5,3);
\fill[gray!22] (2,3) rectangle (3.5,4);
\fill[gray!22] (2,4) rectangle (3.5,6);
\fill[gray!22] (3.5,4) rectangle (5,6);
\fill[gray!55] (0,3) rectangle (2,4);
\fill[gray!55] (0,4) rectangle (2,6);
\draw[thick] (2,0.6)--(2,1.6);
\draw[thick] (5,6)--(6,6);
\draw[thick] (3.5,3)--(3.5,4);
\draw[thick] (2,1.6)--(2,3);
\draw[thick] (3.5,1.6)--(3.5,3);
\draw[thick] (2,1.6)--(3.5,1.6);
\draw[thick] (5,4)--(5,6);
\draw[thick] (3.5,4)--(5,4);
\draw[thick] (0,3)--(2,3);
\draw[dotted] (-0.4,3)--(7,3);
\fill (0,3) circle (3pt);
\fill (6,6) circle (3pt);
\fill (2,0.6) circle (3pt);
\fill (3.5,1.6) circle (3pt);
\fill (5,4) circle (3pt);
\node[left] at (0,3) {$p$};
\node[above right] at (6,6) {$q$};
\node[below] at (2,0.6) {$\ell=r$};
\node at (3,-1.6) {(b) term~(B)};
\end{tikzpicture}\hfill\begin{tikzpicture}[scale=0.40]
\fill[gray!22] (0,1.2) rectangle (1.5,1.6);
\fill[gray!22] (0,1.6) rectangle (1.5,3.4);
\fill[gray!22] (1.5,1.6) rectangle (4,3.4);
\fill[gray!22] (4,1.6) rectangle (5.5,3.4);
\fill[gray!55] (0,3.4) rectangle (1.5,6);
\fill[gray!55] (1.5,3.4) rectangle (4,6);
\draw[thick] (0,0)--(0,1.2);
\draw[thick] (5.5,3.4)--(7,3.4);
\draw[thick] (1.5,1.2)--(1.5,1.6);
\draw[thick] (0,1.2)--(1.5,1.2);
\draw[thick] (1.5,1.6)--(4,1.6);
\draw[thick] (5.5,1.6)--(5.5,3.4);
\draw[thick] (4,1.6)--(5.5,1.6);
\draw[thick] (4,3.4)--(5.5,3.4);
\draw[thick] (4,3.4)--(4,6);
\draw[dotted] (4,-0.4)--(4,6.6);
\fill (0,0) circle (3pt);
\fill (4,6) circle (3pt);
\fill (7,3.4) circle (3pt);
\fill (1.5,1.2) circle (3pt);
\fill (5.5,1.6) circle (3pt);
\node[below left] at (0,0) {$p$};
\node[above] at (4,6) {$q$};
\node[right] at (7,3.4) {$u=r$};
\node at (3.5,-1.6) {(c) term~(C)};
\end{tikzpicture}\hfill\begin{tikzpicture}[scale=0.40]
\fill[gray!22] (4,1.2) rectangle (5.5,2.2);
\fill[gray!55] (0,3.5) rectangle (2.6,5.5);
\draw[thick] (4,0.5)--(4,1.2);
\draw[thick] (5.5,2.2)--(7,2.2);
\draw[thick] (2.6,3.5)--(2.6,5.5);
\draw[thick] (0,3.5)--(2.6,3.5);
\draw[thick] (4,1.2)--(4,2.2);
\draw[thick] (5.5,1.2)--(5.5,2.2);
\draw[thick] (4,1.2)--(5.5,1.2);
\draw[thick] (4,2.2)--(5.5,2.2);
\draw[dotted] (-0.4,3.5)--(7.6,3.5); \draw[dotted] (2.6,-0.4)--(2.6,6);
\fill (0,3.5) circle (3pt);
\fill (2.6,5.5) circle (3pt);
\fill (4,0.5) circle (3pt);
\fill (5.5,1.2) circle (3pt);
\fill (7,2.2) circle (3pt);
\node[left] at (0,3.5) {$p$};
\node[above] at (2.6,5.5) {$q$};
\node[below] at (4,0.5) {$\ell=r$};
\node[right] at (7,2.2) {$u=s$};
\node at (3.5,-1.6) {(d) term~(D)};
\end{tikzpicture}
\caption{Lemmas~\ref{lem:cases} and~\ref{lem:stair}, and the four terms of the recurrences \eqref{eq:Tw}, \eqref{eq:Tn} and~\eqref{eq:Ta}. In each panel, the black points form a set $A$ admissible for $(p,q)$, and $R(A)$ is the union of the shaded region and the thick lines. The thick segments trace portions of the boundary of the auxiliary region $R(A)$. The dark part is the set $K$ added by the term, and the light part is the region $R(A')$ of the smaller set $A'$ of the lemma. (a)~A staircase set; $r$ is the point of Lemma~\ref{lem:stair}, and $K=(\{p_x\}\times[p_y,q_y])\cup([p_x,r_x]\times[r_y,q_y])$. (b)~Case~(b) of Lemma~\ref{lem:cases}, with $K=[p_x,\ell_x]\times[p_y,q_y]$. (c)~Case~(c), with $K=[p_x,q_x]\times[u_y,q_y]$. (d)~Case~(d), with $K=[p_x,q_x]\times[p_y,q_y]$; here $R(A)$ is not connected. The dotted lines are the lines $y=p_y$ and $x=q_x$.}
\label{fig:cases}
\end{figure}

\begin{lemma}\label{lem:cases}
Let $A$ be admissible for $(p,q)$, and let $\ell$ and $u$ be as above. Then at least one of the following four cases holds.
\begin{enumerate}[label=(\alph*),leftmargin=*]
\item The points $\ell$ and $u$ do not exist. Then $A$ is a staircase set for $(p,q)$.
\item The point $\ell$ exists and $\ell_x<q_x$. Then the set $A_1=\{t\in A: t_x\ge\ell_x\}$ is admissible for $(\ell,q)$, and $R(A)=([p_x,\ell_x]\times[p_y,q_y])\cup R(A_1)$.
\item The point $u$ exists and $u_y>p_y$. Then the set $A_2=\{t\in A: t_y\le u_y\}$ is admissible for $(p,u)$, and $R(A)=([p_x,q_x]\times[u_y,q_y])\cup R(A_2)$.
\item The points $\ell$ and $u$ exist, $\ell_x>q_x$ and $u_y<p_y$. Then $\ell\preceq u$, the set $A_3=\{t\in A: t_x\ge\ell_x\}$ is admissible for $(\ell,u)$, and $R(A)=([p_x,q_x]\times[p_y,q_y])\cup R(A_3)$.
\end{enumerate}
Conversely, let $r,s\in P$.
\begin{itemize}[leftmargin=*]
\item If $p_x<r_x<q_x$, $r_y<p_y$ and $A_1$ is admissible for $(r,q)$, then case~(b) holds for $A=A_1\cup\{p\}$, with $\ell=r$.
\item If $r_x>q_x$, $p_y<r_y<q_y$ and $A_2$ is admissible for $(p,r)$, then case~(c) holds for $A=A_2\cup\{q\}$, with $u=r$.
\item If $r_x>q_x$, $r\preceq s$, $s_y<p_y$ and $A_3$ is admissible for $(r,s)$, then case~(d) holds for $A=A_3\cup\{p,q\}$, with $\ell=r$ and $u=s$.
\end{itemize}
\end{lemma}

Lemma~\ref{lem:cases} is the case analysis in the proof of Lemma~3.3 of~\cite{GA21}, where $\ell$ and $u$ play the roles of the points $p^-$ and $q^-$. Figure~\ref{fig:cases}(b)--(d) shows the three cases~(b), (c) and~(d).

The following lemma is the analogue of Lemma~\ref{lem:cases} for staircase sets.

\begin{lemma}\label{lem:stair}
Let $p\prec q$, let $A$ be a staircase set for $(p,q)$, and let $r$ be the 2-extremal point of $A\setminus\{p\}$ with the smallest $x$-coordinate. Then $p\prec r\preceq q$, the set $A_0=\{t\in A: t_x\ge r_x\}$ is a staircase set for $(r,q)$, and
\[
R(A)=\bigl(\{p_x\}\times[p_y,q_y]\bigr)\cup\bigl([p_x,r_x]\times[r_y,q_y]\bigr)\cup R(A_0).
\]
Conversely, if $p\prec r\preceq q$ and $A_0$ is a staircase set for $(r,q)$, then this holds for $A=A_0\cup\{p\}$.
\end{lemma}

Lemma~\ref{lem:stair} is the decomposition behind the recurrence~(3.1) of~\cite{GA21} for 2-staircases; see Figure~\ref{fig:cases}(a).

\paragraph{The tables.} For $p\preceq q$, we define the tables $C$ and $T$ as follows. All maxima are over sets $A\subseteq P$, and the maximum over an empty family is $-\infty$. If $p\preceq q$ does not hold, then we set $C(p,q)=T(p,q)=-\infty$.
\begin{itemize}[leftmargin=*]
\item \textsf{MaxWeightRCH}: $C(p,q)$ is the maximum of $W(R(A))$ over all staircase sets $A$ for $(p,q)$, and $T(p,q)$ is the maximum of $W(R(A))$ over all sets $A$ admissible for $(p,q)$.
\item \textsf{MaxEmptyRCH}: $C(p,q)$ and $T(p,q)$ are the maxima of $|A|$ over the same families, but only over the sets $A$ such that $\Phi(\inter(R(A)))$ holds.
\item \textsf{MaxAreaRCH}: $C(p,q)$ and $T(p,q)$ are the maxima of $\Area(R(A))$ over the same families as for \textsf{MaxEmptyRCH}.
\end{itemize}

The following lemma gives the recurrences for the three problems. Its four terms~(A) to~(D) correspond to the four cases of Lemma~\ref{lem:cases}.

\begin{lemma}\label{lem:rec}
In all the formulas below, $r$ ranges over $P$. Notice that $W(\{p,q\})=w(p)$ if $p=q$, and $W(\{p,q\})=w(p)+w(q)$ if $p\neq q$.
In the three problems, for every pair $p,r\in P$, let
\begin{equation}\label{eq:U}
U(p,r)=\max\bigl\{\,T(r,s) : s\in(r_x,\infty)\times(r_y,p_y)\,\bigr\}.
\end{equation}

For \textsf{MaxWeightRCH}, the tables satisfy
\begin{equation}\label{eq:Cw}
C(p,p)=w(p),\qquad C(p,q)=w(p)+\max_{r\in B(p,q)\cup\{q\}}\Bigl\{C(r,q)+W\bigl((p_x,r_x)\times(r_y,q_y)\bigr)\Bigr\}\quad(p\prec q),
\end{equation}
\begin{equation}\label{eq:Tw}
T(p,q)=\max\begin{cases}
C(p,q) & \text{(A)}\\[2pt]
w(p)+\max\limits_{r\in(p_x,q_x)\times(-\infty,p_y)}\bigl\{T(r,q)+W\bigl((p_x,r_x)\times(p_y,q_y)\bigr)\bigr\} & \text{(B)}\\[2pt]
w(q)+\max\limits_{r\in(q_x,\infty)\times(p_y,q_y)}\bigl\{T(p,r)+W\bigl((p_x,q_x)\times(r_y,q_y)\bigr)\bigr\} & \text{(C)}\\[2pt]
W(\{p,q\})+W\bigl(B(p,q)\bigr)+\max\limits_{r\in(q_x,\infty)\times(-\infty,p_y)}\max\{T(r,r),\,U(p,r)\} & \text{(D)}
\end{cases}
\end{equation}

For \textsf{MaxEmptyRCH}, the tables satisfy
\begin{equation}\label{eq:Cn}
C(p,p)=1,\qquad C(p,q)=1+\max_{\substack{r\in B(p,q)\cup\{q\}\\ \Phi((p_x,r_x)\times(r_y,q_y))}} C(r,q)\quad(p\prec q),
\end{equation}
\begin{equation}\label{eq:Tn}
T(p,q)=\max\begin{cases}
C(p,q) & \text{(A)}\\[2pt]
1+\max\limits_{\substack{r\in(p_x,q_x)\times(-\infty,p_y)\\ \Phi((p_x,r_x)\times(p_y,q_y))}} T(r,q) & \text{(B)}\\[2pt]
1+\max\limits_{\substack{r\in(q_x,\infty)\times(p_y,q_y)\\ \Phi((p_x,q_x)\times(r_y,q_y))}} T(p,r) & \text{(C)}\\[2pt]
|\{p,q\}|+\max\limits_{r\in(q_x,\infty)\times(-\infty,p_y)}\max\{T(r,r),U(p,r)\}\;\text{if } \Phi(B(p,q)) & \text{(D)}
\end{cases}
\end{equation}

For \textsf{MaxAreaRCH}, the tables satisfy
\begin{equation}\label{eq:Ca}
C(p,p)=0,\qquad C(p,q)=\max_{\substack{r\in B(p,q)\cup\{q\}\\ \Phi((p_x,r_x)\times(r_y,q_y))}}\bigl\{(r_x-p_x)(q_y-r_y)+C(r,q)\bigr\}\quad(p\prec q),
\end{equation}
\begin{equation}\label{eq:Ta}
T(p,q)=\max\begin{cases}
C(p,q) & \text{(A)}\\[2pt]
\max\limits_{\substack{r\in(p_x,q_x)\times(-\infty,p_y)\\ \Phi((p_x,r_x)\times(p_y,q_y))}}\bigl\{(r_x-p_x)(q_y-p_y)+T(r,q)\bigr\} & \text{(B)}\\[2pt]
\max\limits_{\substack{r\in(q_x,\infty)\times(p_y,q_y)\\ \Phi((p_x,q_x)\times(r_y,q_y))}}\bigl\{(q_x-p_x)(q_y-r_y)+T(p,r)\bigr\} & \text{(C)}\\[2pt]
(q_x-p_x)(q_y-p_y)+\max\limits_{r\in(q_x,\infty)\times(-\infty,p_y)}\max\{T(r,r),U(p,r)\}\;\text{if } \Phi(B(p,q)) & \text{(D)}
\end{cases}
\end{equation}
In Equation~\eqref{eq:Tn} and Equation~\eqref{eq:Ta}, term~(D) is $-\infty$ if $\Phi(B(p,q))$ does not hold. Moreover, assume that we compute the rows of $T$ in decreasing order of $p_x$, and the entries of each row in decreasing order of $q_x$. Then every value on the right side of Equation~\eqref{eq:Tw}, Equation~\eqref{eq:Tn} and Equation~\eqref{eq:Ta} is computed before it is used.
\end{lemma}

The recurrences of Lemma~\ref{lem:rec} are the recurrences (4.11)--(4.13), (4.1)--(4.3) and (4.6)--(4.8) of~\cite{GA21}, written in coordinates. Each term corresponds to one case of Lemmas~\ref{lem:cases} and~\ref{lem:stair}, as Figure~\ref{fig:cases} shows. In each case, $R(A)$ is the union of the set $K$ and of the region $R(A')$ of a smaller set $A'$. The interiors of $K$ and $R(A')$ are disjoint, and they meet only on a line through $\ell$, $u$ or $r$. Hence, in term~(B) we add the weight of $p$ and of the open rectangle $(p_x,r_x)\times(p_y,q_y)$, or its area, or we ask that it contains no point of $P$; the other terms are similar. In term~(D), the value $\max\{T(r,r),U(p,r)\}$ comes from the two possibilities $u=r$ and $r\prec u$ for the point $u$ of Lemma~\ref{lem:cases}.

\subsection{4-separators}

The table $T'$ is the table $T$ rotated by 180 degrees. More precisely, for a point $p=(x,y)$ let $\rho(x,y)=(-x,-y)$. For $p\preceq q$, let $T'(p,q)$ be the value $T(\rho(q),\rho(p))$ for the point set $\rho(P)=\{\rho(p) : \;  p\in P\}$, with the same weights. We say that $A$ is admissible for $T'(p,q)$ if $\rho(A)$ is admissible for $(\rho(q),\rho(p))$, and we let $R'(A)$ be the image of $R(\rho(A))$ under $\rho$. Note that $R'(A)$ is contained in $(-\infty,q_x]\times[p_y,\infty)$, and that it is defined by $M_1(A)$, $M_3(A)$ and $M_4(A)$.

The following lemma shows that a vertically separable hull is the union of a region of $T'$, a rectangle $J$, and a region of $T$.

\begin{figure}[t]
\centering
\begin{tikzpicture}[scale=0.62]
\fill[gray!22] (1,3) rectangle (1.5,3.6);
\fill[gray!22] (1,3.6) rectangle (1.5,4.2);
\fill[gray!22] (1.5,1.8) rectangle (2,2.5);
\fill[gray!22] (1.5,2.5) rectangle (2,3);
\fill[gray!22] (1.5,3) rectangle (2,3.6);
\fill[gray!22] (1.5,3.6) rectangle (2,4.2);
\fill[gray!22] (3,1) rectangle (4,1.6);
\fill[gray!22] (3,1.6) rectangle (4,1.8);
\fill[gray!22] (3,1.8) rectangle (4,2.5);
\fill[gray!22] (3,2.5) rectangle (4,3);
\fill[gray!22] (3,3) rectangle (4,3.6);
\fill[gray!22] (3,3.6) rectangle (4,4.2);
\fill[gray!22] (3,4.2) rectangle (4,5);
\fill[gray!22] (4,1) rectangle (5,1.6);
\fill[gray!22] (4,1.6) rectangle (5,1.8);
\fill[gray!22] (4,1.8) rectangle (5,2.5);
\fill[gray!22] (4,2.5) rectangle (5,3);
\fill[gray!22] (4,3) rectangle (5,3.6);
\fill[gray!22] (5,0.8) rectangle (6,1);
\fill[gray!22] (5,1) rectangle (6,1.6);
\fill[gray!22] (5,1.6) rectangle (6,1.8);
\fill[gray!22] (5,1.8) rectangle (6,2.5);
\fill[gray!22] (5,2.5) rectangle (6,3);
\fill[gray!22] (5,3) rectangle (6,3.6);
\fill[gray!22] (6,0.8) rectangle (7,1);
\fill[gray!22] (6,1) rectangle (7,1.6);
\fill[gray!22] (6,1.6) rectangle (7,1.8);
\fill[gray!22] (6,1.8) rectangle (7,2.5);
\fill[gray!22] (7,1.6) rectangle (8,1.8);
\fill[gray!22] (7,1.8) rectangle (8,2.5);
\fill[gray!55] (2,1.8) rectangle (3,2.5);
\fill[gray!55] (2,2.5) rectangle (3,3);
\fill[gray!55] (2,3) rectangle (3,3.6);
\fill[gray!55] (2,3.6) rectangle (3,4.2);
\fill[gray!55] (2,4.2) rectangle (3,5);
\draw[thick] (2,5)--(2,6);
\draw[thick] (5,0)--(5,0.8);
\draw[thick] (8,2.5)--(9,2.5);
\draw[thick] (0,3)--(1,3);
\draw[thick] (2,1.8)--(3,1.8);
\draw[thick] (3,1.6)--(3,1.8);
\draw[thick] (8,1.6)--(8,1.8);
\draw[thick] (7,1.6)--(8,1.6);
\draw[thick] (1,3)--(1,3.6);
\draw[thick] (1,3)--(1.5,3);
\draw[thick] (1.5,2.5)--(1.5,3);
\draw[thick] (6,2.5)--(7,2.5);
\draw[thick] (7,0.8)--(7,1);
\draw[thick] (6,0.8)--(7,0.8);
\draw[thick] (6,2.5)--(6,3);
\draw[thick] (3,1)--(3,1.6);
\draw[thick] (3,1)--(4,1);
\draw[thick] (4,3.6)--(5,3.6);
\draw[thick] (4,4.2)--(4,5);
\draw[thick] (3,5)--(4,5);
\draw[thick] (1.5,1.8)--(1.5,2.5);
\draw[thick] (1.5,1.8)--(2,1.8);
\draw[thick] (1.5,4.2)--(2,4.2);
\draw[thick] (5,0.8)--(5,1);
\draw[thick] (5,0.8)--(6,0.8);
\draw[thick] (4,3.6)--(4,4.2);
\draw[thick] (4,1)--(5,1);
\draw[thick] (2,4.2)--(2,5);
\draw[thick] (2,5)--(3,5);
\draw[thick] (8,1.8)--(8,2.5);
\draw[thick] (7,2.5)--(8,2.5);
\draw[thick] (1,3.6)--(1,4.2);
\draw[thick] (1,4.2)--(1.5,4.2);
\draw[thick] (7,1)--(7,1.6);
\draw[thick] (6,3)--(6,3.6);
\draw[thick] (5,3.6)--(6,3.6);
\draw[dotted] (2,-0.6)--(2,6.4); \draw[dotted] (3,-0.6)--(3,6.4);
\fill (0,3) circle (3pt);
\fill (1,4.2) circle (3pt);
\fill (2,6) circle (3pt);
\fill (4,5) circle (3pt);
\fill (6,3.6) circle (3pt);
\fill (9,2.5) circle (3pt);
\fill (1.5,1.8) circle (3pt);
\fill (3,1) circle (3pt);
\fill (5,0) circle (3pt);
\fill (7,0.8) circle (3pt);
\fill (8,1.6) circle (3pt);
\node[below left] at (1.5,1.8) {$p$};
\node[above] at (2,6) {$q$};
\node[below] at (3,1) {$r$};
\node[above right] at (4,5) {$s$};
\node at (-0.4,5) {\small $R'(A)$};
\node at (2.5,2.9) {\small $J$};
\node at (5.8,2.2) {\small $R(D)$};
\node at (4.5,-1.6) {(a) $p_y<s_y$};
\end{tikzpicture}\hspace{1.2cm}\begin{tikzpicture}[scale=0.62]
\fill[gray!22] (0.8,3) rectangle (1.5,4.4);
\fill[gray!22] (0.8,4.4) rectangle (1.5,4.6);
\fill[gray!22] (1.5,2) rectangle (1.6,3);
\fill[gray!22] (1.5,3) rectangle (1.6,4.4);
\fill[gray!22] (1.5,4.4) rectangle (1.6,4.6);
\fill[gray!22] (1.6,2) rectangle (2.8,3);
\fill[gray!22] (1.6,3) rectangle (2.8,4.4);
\fill[gray!22] (4,0.6) rectangle (4.8,1.2);
\fill[gray!22] (4,1.2) rectangle (4.8,1.8);
\fill[gray!22] (4.8,0.6) rectangle (5.5,1.2);

\draw[thick] (1.6,4.6)--(1.6,5.6);
\draw[thick] (5.5,0.2)--(5.5,0.6);
\draw[thick] (5.5,1.2)--(6.5,1.2);
\draw[thick] (0,3)--(0.8,3);
\draw[thick] (1.5,2)--(1.5,3);
\draw[thick] (1.5,2)--(1.6,2);
\draw[thick] (2.8,2)--(2.8,3);
\draw[thick] (1.6,2)--(2.8,2);
\draw[thick] (0.8,3)--(0.8,4.4);
\draw[thick] (0.8,3)--(1.5,3);
\draw[thick] (5.5,0.6)--(5.5,1.2);
\draw[thick] (4.8,0.6)--(5.5,0.6);
\draw[thick] (4.8,1.2)--(5.5,1.2);
\draw[thick] (4,0.6)--(4,1.2);
\draw[thick] (4,0.6)--(4.8,0.6);
\draw[thick] (1.6,4.4)--(1.6,4.6);
\draw[thick] (1.5,4.6)--(1.6,4.6);
\draw[thick] (0.8,4.4)--(0.8,4.6);
\draw[thick] (0.8,4.6)--(1.5,4.6);
\draw[thick] (2.8,3)--(2.8,4.4);
\draw[thick] (1.6,4.4)--(2.8,4.4);
\draw[thick] (4,1.2)--(4,1.8);
\draw[thick] (4.8,1.2)--(4.8,1.8);
\draw[thick] (4,1.8)--(4.8,1.8);
\draw[dotted] (2.8,-0.4)--(2.8,6); \draw[dotted] (4,-0.4)--(4,6);
\fill (0,3) circle (3pt);
\fill (0.8,4.6) circle (3pt);
\fill (1.6,5.6) circle (3pt);
\fill (1.5,2) circle (3pt);
\fill (2.8,4.4) circle (3pt);
\fill (4,0.6) circle (3pt);
\fill (4.8,1.8) circle (3pt);
\fill (5.5,0.2) circle (3pt);
\fill (6.5,1.2) circle (3pt);
\node[below] at (1.5,2) {$p$};
\node[above right] at (2.8,4.4) {$q$};
\node[below left] at (4,0.6) {$r$};
\node[above] at (4.8,1.8) {$s$};
\node at (2.05,3.2) {\small $R'(A)$};
\node at (5.9,-0.35) {\small $R(D)$};
\node at (3.25,-1.4) {(b) $p_y>s_y$, so $J=\emptyset$};
\end{tikzpicture}
\caption{Lemma~\ref{lem:sep}, Corollary~\ref{cor:join} and Theorem~\ref{thm:reduction}. In both panels, $S$ is the set of black points, $(p,q,r,s)$ is the 4-separator of $\RCH(S)$, and the dotted lines are $x=q_x$ and $x=r_x$. The hull is the union of $R'(A)$ (light, on the left), of $\overline{J}$ (dark) and of $R(D)$ (light, on the right). (a)~$p_y<s_y$, so $J=(q_x,r_x)\times(p_y,s_y)$ is not empty; here $q=d$. (b)~$p_y>s_y$, so $J=\emptyset$ and $\RCH(S)$ is not connected.}
\label{fig:separator}
\end{figure}
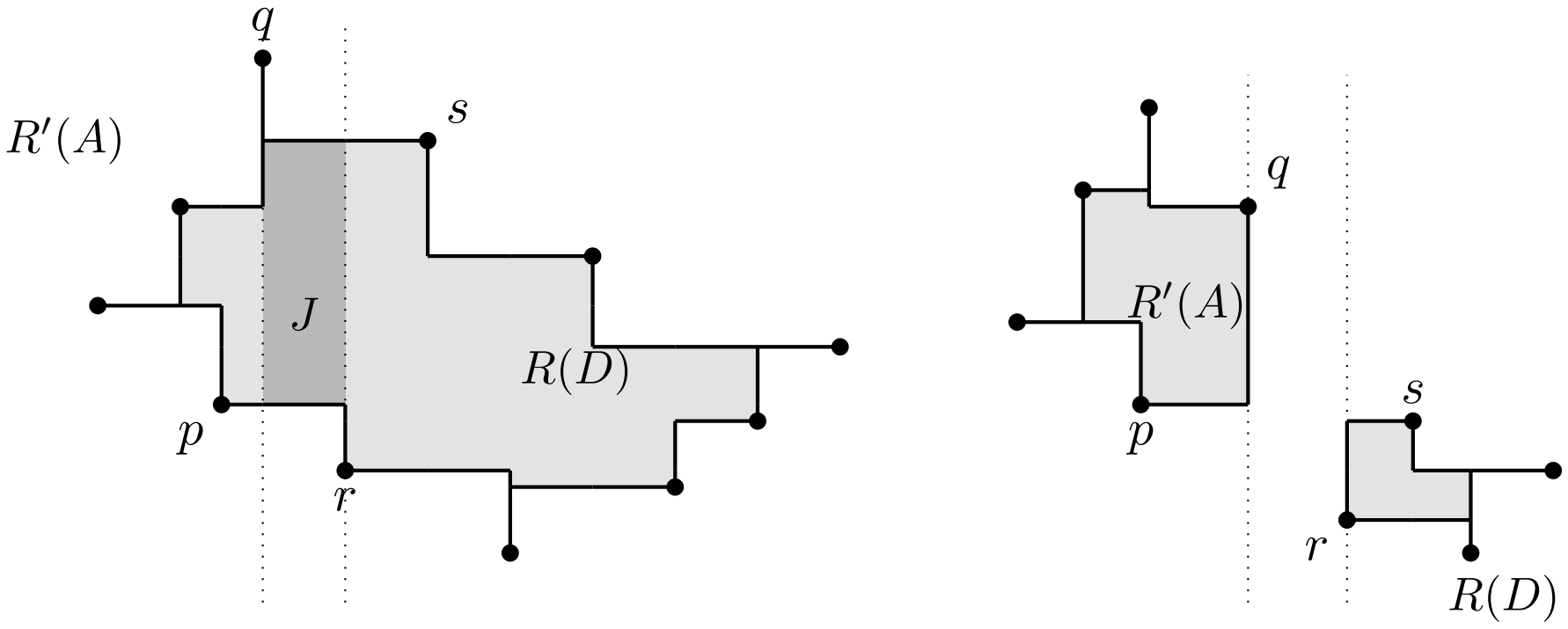

\begin{lemma}\label{lem:sep}
Let $S\subseteq P$ be extremal, with $|S|\ge2$, such that $\RCH(S)$ is vertically separable. Then $\RCH(S)$ has a 4-separator $(p,q,r,s)$, as defined in~\cite[Definition~3.4]{GA21}, such that
\begin{equation}\label{eq:sep}
p\preceq q,\qquad r\preceq s,\qquad q_x<r_x,\qquad r_y<p_y,\qquad s_y<q_y,
\end{equation}
and such that the following holds. The set $A=\{t\in S: t_x\le q_x\}$ is admissible for $T'(p,q)$, the set $D=\{t\in S: t_x\ge r_x\}$ is admissible for $(r,s)$, $S=A\cup D$, and
\begin{equation}\label{eq:union}
\RCH(S)=R'(A)\cup\overline{J}\cup R(D),\qquad\text{where } J=(q_x,r_x)\times(p_y,s_y)
\end{equation}
and $\overline{J}$ is the closure of $J$. If $p_y>s_y$, then $J=\emptyset$. The three sets in Equation~\eqref{eq:union} have pairwise disjoint interiors. Conversely, if $p,q,r,s\in P$ satisfy Equation~\eqref{eq:sep}, $A$ is admissible for $T'(p,q)$ and $D$ is admissible for $(r,s)$, then Equation~\eqref{eq:union} holds for $S=A\cup D$.
\end{lemma}

Lemma~\ref{lem:sep} follows from Lemma~3.5 of~\cite{GA21} and from the discussion that follows it: we choose $r$ as the first 1-extremal point of $S$ to the right of $d$, $p$ as the 1-extremal point that precedes $r$, $q$ as the last 3-extremal point of $S$ to the left of $r$, and $s$ as the 3-extremal point that follows $q$. Figure~\ref{fig:separator} shows two examples.

\begin{corollary}\label{cor:join}
Let $S$, $p$, $q$, $r$, $s$, $A$, $D$ and $J$ be as in Lemma~\ref{lem:sep}. Then:
\begin{enumerate}[leftmargin=*]
\item $W(\RCH(S))=W(R'(A))+W(J)+W(R(D))$.
\item $\Phi(\inter(\RCH(S)))$ holds if and only if $\Phi(\inter(R'(A)))$, $\Phi(\inter(R(D)))$ and $\Phi(J)$ hold.
\item $\Area(\RCH(S))=\Area(R'(A))+\Area(J)+\Area(R(D))$.
\end{enumerate}
\end{corollary}

Corollary~\ref{cor:join} is implicit in Sections~3 and~4 of~\cite{GA21}. We include a short proof.

\begin{proof}
The set $R'(A)$ is contained in the half-plane $x\le q_x$, and the set $R(D)$ is contained in the half-plane $x\ge r_x$, where $q_x<r_x$. Assume first that $p_y>s_y$. Then $J=\emptyset$, and $\RCH(S)$ is the union of the two disjoint closed sets $R'(A)$ and $R(D)$. Hence the weight and the area are additive, and the interior of $\RCH(S)$ is the union of the interiors of $R'(A)$ and $R(D)$.

Assume now that $p_y<s_y$. By Equation~\eqref{eq:sep}, we have $p_x<q_x<r_x<s_x$ and $r_y<p_y<s_y<q_y$. By general position, the only points of $P$ that can lie on the vertical sides of $J$ are $q$ and $r$, and their $y$-coordinates are not in $[p_y,s_y]$. The only points of $P$ that can lie on the horizontal sides of $J$ are $p$ and $s$, and their $x$-coordinates are not in $[q_x,r_x]$. Hence no point of $P$ lies on the boundary of $J$. The three sets of Equation~\eqref{eq:union} have pairwise disjoint interiors, and they meet only on the vertical sides of $J$. This gives the first and the third facts. For the second fact, note that a point of the interior of $\RCH(S)$ that is in none of the interiors of $R'(A)$, $J$ and $R(D)$ lies on the boundary of $J$, so it is not a point of $P$.
\end{proof}

As a consequence, we obtain the following theorem. It reduces the three problems to the computation of the tables and of a maximum over 4-separators.

\begin{theorem}\label{thm:reduction}
Let $J=(q_x,r_x)\times(p_y,s_y)$, where $J=\emptyset$ if $p_y>s_y$. For $P$ and for its reflection about the $x$-axis, consider the values
\begin{align}
&\max_{\eqref{eq:sep}}\bigl\{T'(p,q)+W(J)+T(r,s)\bigr\},\label{eq:joinW}\\
&\max_{\eqref{eq:sep},\ \Phi(J)}\bigl\{T'(p,q)+T(r,s)\bigr\},\label{eq:joinN}\\
&\max_{\eqref{eq:sep},\ \Phi(J)}\bigl\{T'(p,q)+\Area(J)+T(r,s)\bigr\}.\label{eq:joinA}
\end{align}
Then:
\begin{itemize}[leftmargin=*]
\item the optimum of \textsf{MaxWeightRCH} is the maximum of $0$, of the largest weight $w(t)$, $t\in P$, and of the values in
Equation~\eqref{eq:joinW};
\item the optimum of \textsf{MaxEmptyRCH} is the maximum of $\min\{n,1\}$ and of the values in Equation~\eqref{eq:joinN};
\item the optimum of \textsf{MaxAreaRCH} is the maximum of $0$ and of the values in Equation~\eqref{eq:joinA}.
\end{itemize}
\end{theorem}

Theorem~\ref{thm:reduction} follows from Lemmas~\ref{lem:reflect} and~\ref{lem:sep}, Corollary~\ref{cor:join} and the definitions of $T$ and $T'$, as in~\cite[Sections~3 and~4]{GA21}. Note that, for \textsf{MaxWeightRCH}, we may assume that $S$ is extremal, and that, for the other two problems, $S$ is extremal by Observation~\ref{obs:interior}.

\section{Tools}\label{sec:tools}

In this section, the maximum of an empty set is $-\infty$, and no element attains it. When a maximum is finite, our structures also report an element that attains it. We present four tools. The first tool is a sweep, and it is the main ingredient for \textsf{MaxWeightRCH}. The second tool is a well-known structure for upper envelopes of lines. The third tool is a form of multidimensional divide-and-conquer~\cite{Ben80}. The fourth tool combines two groups of points by classes of $y$-coordinates.

\subsection{Rank sweeps}\label{sec:ranksweep}

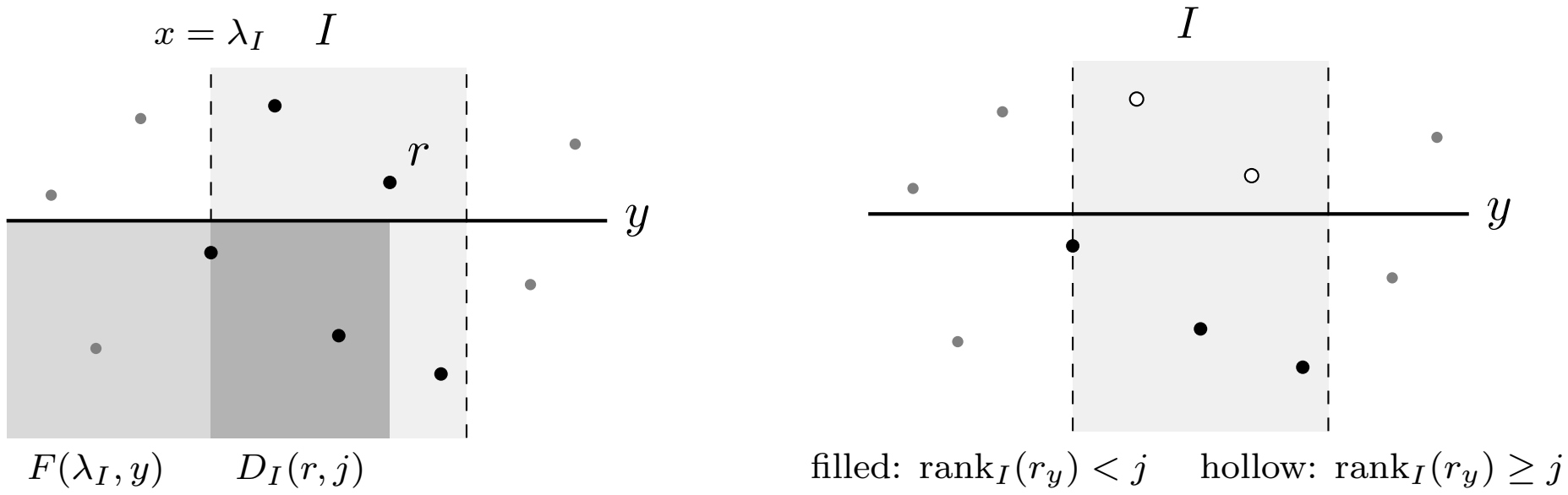
\begin{figure}[t]
\centering
\begin{tikzpicture}[scale=0.5]
\fill[gray!12] (3,-0.4) rectangle (7.0,5.4);
\draw[dashed] (3,-0.4)--(3,5.4); \draw[dashed] (7.0,-0.4)--(7.0,5.4);
\fill[gray!30] (-0.2,-0.4) rectangle (3,3);
\fill[gray!60] (3,-0.4) rectangle (5.8,3);
\node at (1.2,-0.9) {\scriptsize $F(\lambda_I,y)$}; \node at (4.4,-0.9) {\scriptsize $D_I(r,j)$};
\node[above] at (3,5.4) {\scriptsize $x=\lambda_I$};
\draw[thick] (-0.2,3)--(9.2,3); \node[right] at (9.2,3) {$y$};
\fill[gray] (0.5,3.4) circle (2.5pt);
\fill[gray] (1.2,1) circle (2.5pt);
\fill[gray] (1.9,4.6) circle (2.5pt);
\fill[gray] (8,2) circle (2.5pt);
\fill[gray] (8.7,4.2) circle (2.5pt);
\fill (3,2.5) circle (3pt);
\fill (4,4.8) circle (3pt);
\fill (5,1.2) circle (3pt);
\fill (5.8,3.6) circle (3pt);
\fill (6.6,0.6) circle (3pt);
\node[above right] at (5.8,3.6) {$r$};
\node at (4.8,6.0) {\small $I$};
\end{tikzpicture}\hspace{1cm}\begin{tikzpicture}[scale=0.5]
\fill[gray!12] (3,-0.4) rectangle (7.0,5.4);
\draw[dashed] (3,-0.4)--(3,5.4); \draw[dashed] (7.0,-0.4)--(7.0,5.4);
\draw[thick] (-0.2,3)--(9.2,3); \node[right] at (9.2,3) {$y$};
\fill[gray] (0.5,3.4) circle (2.5pt);
\fill[gray] (1.2,1) circle (2.5pt);
\fill[gray] (1.9,4.6) circle (2.5pt);
\fill[gray] (8,2) circle (2.5pt);
\fill[gray] (8.7,4.2) circle (2.5pt);
\fill (3,2.5) circle (3pt);
\fill[white] (4,4.8) circle (3pt); \draw (4,4.8) circle (3pt);
\fill (5,1.2) circle (3pt);
\fill[white] (5.8,3.6) circle (3pt); \draw (5.8,3.6) circle (3pt);
\fill (6.6,0.6) circle (3pt);
\node at (4.8,6.0) {\small $I$};
\node at (4.8,-1.0) {\scriptsize filled: $\mathrm{rank}_I(r_y)<j$ \quad hollow: $\mathrm{rank}_I(r_y)\ge j$};
\end{tikzpicture}
\caption{The rank sweep of Section~\ref{sec:ranksweep}. The points of $I$ (black) are the points of $P$ in the vertical strip; the other points of $P$ are gray. The horizontal line has height $y$, with $\rank_I(y)=j$. Left: $F(r_x,y)$ is the weight of the points in the two shaded regions, $F(\lambda_I,y)$ (light) and $D_I(r,j)$ (dark), as in Observation~\ref{obs:rank}. Right: the maximum $G^{<}(j)$ is taken over the points of $I$ below the line (filled), and the maximum $G^{>}(j)$ over the points of $I$ above the line (hollow).}
\label{fig:sweep}
\end{figure}

In this subsection, $I\subseteq P$ is a set of $m$ points that are consecutive in the $x$-order of $P$, and $\lambda_I$ is the smallest $x$-coordinate of a point of $I$. Given a set $I\subseteq P$ and a real number $y$, let $\rank_I(y)$ be the number of points $t\in I$ with $t_y<y$. In particular, if $t\in I$, then $\rank_I(t_y)$ is the position of $t$ in the $y$-order of $I$, counting from $0$. For $r\in I$ and $j\in\{0,1,\dots,m\}$, let $D_I(r,j)$ be the total weight of the points $t\in I$ such that $t_x<r_x$ and $\rank_I(t_y)<j$ (see Figure~\ref{fig:sweep}).

\begin{observation}\label{obs:rank}
For every $r\in I$ and every real number $y$, we have $$F(r_x,y)=F(\lambda_I,y)+D_I(r,\rank_I(y)).$$
\end{observation}

\begin{proof}
Since $I$ is consecutive in the $x$-order of $P$, the points $t$ of $P$ with $\lambda_I\le t_x<r_x$ are exactly the points of $I$ with $t_x<r_x$. Such a point satisfies $t_y<y$ if and only if $\rank_I(t_y)<\rank_I(y)$.
\end{proof}

Observation~\ref{obs:rank} is the key fact of this paper. The value $F(r_x,y)$ depends on all the points of $P$. However, the difference $F(r_x,y)-F(\lambda_I,y)$ depends on $y$ only through $\rank_I(y)$, which takes only $m+1$ values.

\begin{lemma}\label{lem:sweep}
Let $I$ be as above, sorted by $x$-coordinate and by $y$-coordinate, and let $\alpha(r)\in\R\cup\{-\infty\}$ be given for every $r\in I$. For $j=0,1,\dots,m$, let
\begin{align*}
G^{<}(j)&=\max\{\,\alpha(r)-D_I(r,j) : r\in I,\ \rank_I(r_y)<j\,\},\\
G^{>}(j)&=\max\{\,\alpha(r)-D_I(r,j) : r\in I,\ \rank_I(r_y)\ge j\,\}.
\end{align*}
Then we can compute all these values, and a maximizing point $r$ for each finite value, in $O(m\log m)$ time and $O(m)$ space. The same holds if we remove the term $D_I(r,j)$.
\end{lemma}

\begin{proof}
We use a segment tree whose leaves are the points of $I$ in $x$-order. Every leaf $r$ stores the value $\alpha(r)-D_I(r,j)$ for the current value of $j$, or $-\infty$ if $r$ is not active. With lazy propagation, the tree can do each of the following operations in $O(\log m)$ time~\cite{PS85}: add a value to all the leaves to the right of a given leaf, activate a leaf, and report the maximum value and a leaf that attains it.

To compute $G^{<}$, we let $j$ go from $0$ to $m$. At step $j$, we report the maximum at the root as $G^{<}(j)$. Then, if $j<m$, let $t$ be the point of $I$ with $\rank_I(t_y)=j$. Note that $D_I(r,j+1)=D_I(r,j)+w(t)$ if $t_x<r_x$, and $D_I(r,j+1)=D_I(r,j)$ otherwise. Hence we subtract $w(t)$ from all the leaves to the right of $t$. Then we activate $t$ with the value $\alpha(t)-D_I(t,j+1)$. By Observation~\ref{obs:rank}, this value is $\alpha(t)-F(t_x,t_y)+F(\lambda_I,t_y)$.

To compute $G^{>}$, we set $G^{>}(m)=-\infty$, and we let $j$ go from $m-1$ down to $0$. At step $j$, let $t$ be the point of $I$ with $\rank_I(t_y)=j$. We add $w(t)$ to all the leaves to the right of $t$. Then we activate $t$ with the value $\alpha(t)-F(t_x,t_y)+F(\lambda_I,t_y)$, and we report the maximum at the root as $G^{>}(j)$.

Each sweep makes $m$ activations, at most $m$ additions and $m+1$ reports. If we remove the term $D_I$, then we do not make the additions.
\end{proof}

\subsection{Upper envelopes of lines}

\begin{lemma}\label{lem:lines}
Let $z_1<z_2<\dots<z_m$ be real numbers, given in a sorted array. We can maintain a set of lines under insertions, so that for every $z_i$ we can report the maximum value at $z_i$ of the lines in the set, and, if the set is nonempty, a line that attains it. Each insertion and each query take $O(\log m)$ time. After $k$ insertions, the structure uses $O(k+1)$ space, besides the array.
\end{lemma}

\begin{proof}
We use the following folklore structure. Consider the balanced binary search tree on the array. Every node of this tree corresponds to a contiguous part of the array and has a middle element. Every node stores at most one line, and we create a node when it receives its first line.

To insert a line $h$, we start at the root. If the current node $v$ stores no line, then we store $h$ at $v$ and we stop. Otherwise, let $g$ be the line stored at $v$. We keep at $v$ the line that is higher at the middle element of $v$. Since two different lines cross at most once, the other line can be higher than the kept line only on one side of the middle element. We continue the insertion of the other line in the child of $v$ on that side, if this child exists.

To query $z_i$, we report the maximum value at $z_i$ of the lines stored on the path from the root to $z_i$. By induction on the insertions, for every $z_i$, the maximum at $z_i$ over all the inserted lines is attained by a line stored on the path of $z_i$. Each operation visits $O(\log m)$ nodes.
\end{proof}

\subsection{Dominance with an inner product}

In the algorithm for solving \textsf{MaxAreaRCH}, we combine ``pairs'' $a=(p,q)$ and $b=(r,s)$, and we maximize a value that contains the area of the rectangle $(q_x,r_x)\times(p_y,s_y)$, which is equal to $(r_x-q_x)(s_y-p_y)$. This area is not a sum of a term that depends only on $a$ and a term that depends only on $b$. If we expand the product, then we obtain a term of $a$, a term of $b$, and the inner product of the vectors $(p_y,q_x)$ and $(-r_x,-s_y)$. Moreover, by the geometry of the problem, $b$ must be compatible with $a$ (in the vector dominance sense, that is, $b$ dominates $a$), and this gives order conditions between the coordinates of $a$ and $b$. The next lemma solves this type of problem: for every $a$, it finds the best compatible $b$ when the value contains an inner product.

\begin{lemma}\label{lem:dom}
Let $d\ge0$ be a fixed integer. Let $\mathcal A$ and $\mathcal B$ be finite sets, and let $N=|\mathcal A|+|\mathcal B|$. Every $a\in\mathcal A$ has real keys $a_1,\dots,a_d$ and a vector $u(a)=(u_1(a),u_2(a))\in\R^2$. Every $b\in\mathcal B$ has real keys $b_1,\dots,b_d$, a real value $\beta(b)$ and a vector $v(b)=(v_1(b),v_2(b))\in\R^2$. The vectors $v(b)$ and the values $\beta(b)$ need not be distinct. We say that $a$ and $b$ are \emph{compatible} if $a_i<b_i$ for $i=1,\dots,d$. For every $a\in\mathcal A$, let
\[
G(a)=\max\{\,\beta(b)+\langle u(a),v(b)\rangle : b\in\mathcal B \text{ and } b \text{ is compatible with } a\,\}.
\]
Then we can compute $G(a)$ for every $a\in\mathcal A$, and a maximizing element $b$ whenever G(a) is finite, in $O(N\log^{d+1}N)$ time and $O(N)$ space.
\end{lemma}

\begin{proof}
We use induction on $d$.

Assume that $d=0$, so that every $a\in\mathcal A$ is compatible with every $b\in\mathcal B$. If $\mathcal B=\emptyset$, then $G(a)=-\infty$ for every $a\in\mathcal A$. Assume now that $\mathcal B\neq\emptyset$. If two elements of $\mathcal B$ have the same vector, then we keep only one with the largest value $\beta$; this does not change any value $G(a)$. For every $b\in\mathcal B$, let $\lambda(b)=(v_1(b),v_2(b),\beta(b))\in\R^3$, and let $V=\{\lambda(b) : b\in\mathcal B\}$. For a vector $u=(u_1,u_2)\in\R^2$, let $f_u$ be the linear function $f_u(x,y,z)=u_1x+u_2y+z$, and let
\[
g(u)=\max_{b\in\mathcal B}f_u(\lambda(b))=\max_{b\in\mathcal B}\bigl\{\beta(b)+u_1v_1(b)+u_2v_2(b)\bigr\}.
\]
Then $G(a)=g(u(a))$ for every $a\in\mathcal A$, and $g(u)$ is attained at a vertex of the convex hull of $V$. Note that the points of $V$ need not be in general position. For example, in Section~\ref{sec:area}, all the items $b=(r,s)$ with the same point $s$ have the same second coordinate $-s_y$, so $V$ can be contained in a plane. Hence we first compute the affine dimension of $V$ in $O(|\mathcal B|)$ time, and we consider the following four cases.
\begin{itemize}[leftmargin=*]
\item Dimension~0. The set $V$ has one point $\lambda(b)$, and $b$ attains $G(a)$ for every $a\in\mathcal A$.
\item Dimension~1. The convex hull of $V$ is a segment. For every $u$, the maximum of $f_u$ over $V$ is attained at an endpoint of this segment. Hence we compare the two endpoints in $O(1)$ time for each $a\in\mathcal A$.
\item Dimension~2. The set $V$ is contained in a plane $\Pi$, and its convex hull is a convex polygon $K$ in $\Pi$. We fix an affine coordinate system in $\Pi$, and we compute $K$ in these coordinates in $O(|\mathcal B|\log|\mathcal B|)$ time. For every $u$, the restriction of $f_u$ to $\Pi$ is an affine function $c_u\cdot x+e_u$ in these coordinates, where $c_u\in\R^2$ and $e_u\in\R$. If $c_u=0$, then every vertex of $K$ attains the maximum. Otherwise, the maximum is attained at a vertex of $K$ that is extreme in the direction $c_u$, and we find such a vertex by binary search in $O(\log|\mathcal B|)$ time~\cite{PS85}.

\item Dimension~3. Since the coefficient of $z$ in $f_u$ is positive, the maximum $g(u)$ is attained at a vertex of the upper hull of $V$, that is, of the part of the boundary of the convex hull of $V$ that is seen from $z=+\infty$. We compute the convex hull of $V$ in $O(|\mathcal B|\log|\mathcal B|)$ time~\cite{PH77}. If the hull is given with triangulated facets, then we first merge the coplanar facets. For every vertex $\lambda(b)$ of the upper hull, let
\[
\Delta_b=\{\,u\in\R^2 : f_u(\lambda(b))\ge f_u(\lambda(b')) \text{ for every } b'\in\mathcal B\,\}.
\]
Each set $\Delta_b$ is an intersection of half-planes, so it is a convex polygon, possibly unbounded. The sets $\Delta_b$ cover the plane, and their interiors are pairwise disjoint. Moreover, $\Delta_b$ and $\Delta_{b'}$ share an edge if and only if $\lambda(b)$ and $\lambda(b')$ are adjacent on the upper hull. Note that a diagonal of a facet does not separate two sets $\Delta_b$; this is why we merge the coplanar facets. Hence the sets $\Delta_b$ form a planar subdivision with $O(|\mathcal B|)$ vertices, edges and faces, and we obtain it from the hull in $O(|\mathcal B|)$ time. We read all the vectors $u(a)$, and we add a bounding box that contains all of them. We triangulate the faces, and we preprocess the result for point location in $O(|\mathcal B|)$ time~\cite{Kir83}. Then, for each of the $|\mathcal A|=O(N)$ vectors $u(a)$, we find in $O(\log|\mathcal B|)$ time~\cite{Kir83} a face $\Delta_b$ that contains $u(a)$. If $u(a)$ lies on an edge or a vertex of the subdivision, then every face that contains $u(a)$ can be used. This identifies an element $b\in\mathcal B$ that attains $G(a)$, and $G(a)=\beta(b)+\langle u(a),v(b)\rangle$.
\end{itemize}
Hence the case $d=0$ takes $O(N\log N)$ time and $O(N)$ space.

Assume now that $d\ge1$. We sort $\mathcal A\cup\mathcal B$ by the $d$-th key. If an element of $\mathcal A$ and an element of $\mathcal B$ have the same key, then we put the element of $\mathcal B$ first. We split the sorted sequence into a first half $\Phi_1$ and a second half $\Phi_2$. Note the following two facts. If $a\in\mathcal A\cap\Phi_1$ and $b\in\mathcal B\cap\Phi_2$, then $a_d<b_d$. If $a\in\mathcal A\cap\Phi_2$ and $b\in\mathcal B\cap\Phi_1$, then $a_d\ge b_d$, so $a$ and $b$ are not compatible. Hence we solve the following three subproblems: the problem with the first $d-1$ keys for $\mathcal A\cap\Phi_1$ and $\mathcal B\cap\Phi_2$, and the problem with $d$ keys, recursively, for $\Phi_1$ and for $\Phi_2$. For every $a\in\mathcal A$, the value $G(a)$ is the maximum of the values obtained for $a$ in these subproblems. Let $T_d(N)$ be the running time with $d$ keys. The sorting takes $O(N\log N)$ time. Hence $T_0(N)=O(N\log N)$, and $T_d(N)\le 2T_d(N/2)+T_{d-1}(N)+O(N\log N)$ for $d\ge1$. We show that $T_d(N)=O(N\log^{d+1}N)$ by induction on $d$. The case $d=0$ is done. Let $d\ge1$. The recursion on the $d$-th key has $O(\log N)$ levels, and the subproblems of each level have total size at most $N$. Besides its two recursive calls, a subproblem of size $N'$ takes $T_{d-1}(N')+O(N'\log N')=O(N'\log^{d}N)$ time, by induction. Hence each level takes $O(N\log^{d}N)$ time, and all the levels take $O(N\log^{d+1}N)$ time. We solve the subproblems one after the other, so the space is $O(N)$.
\end{proof}

\subsection{Combining two groups by classes}

Let $Y=\{y_1<y_2<\dots<y_m\}$ be a set of real numbers. The \emph{classes} of $Y$ are the $m+1$ open intervals $(-\infty,y_1)$, $(y_1,y_2)$, \dots, $(y_m,\infty)$ and the $m$ sets $\{y_1\},\dots,\{y_m\}$. We order the classes from bottom to top. For a point $t$, let $\cl(t)$ be the class that contains $t_y$.

\begin{lemma}\label{lem:classes}
Let $Y$ be as above. Let $P_1$ and $P_2$ be two disjoint subsets of $P$, given in $y$-order, and let $N=|P_1|+|P_2|$. For every $p\in P_1$ and every class $\gamma$, let $\alpha(p,\gamma)\in\R\cup\{-\infty\}$. For every $s\in P_2$ and every class $\gamma$, let $\beta(s,\gamma)\in\R\cup\{-\infty\}$. Assuming the $\alpha$ and $\beta$ are given, we can compute
\[
\max\{\,\alpha\bigl(p,\cl(s)\bigr)+\beta\bigl(s,\cl(p)\bigr) : p\in P_1,\ s\in P_2,\ p_y<s_y\,\},
\]
and a pair $p,s$ that attains it, in $O(mN+m^2+N)$ time and $O(m^2+N)$ space. The same holds with the condition $p_y>s_y$.
\end{lemma}

We use the letters $p$ and $s$ because, when we apply Lemma~\ref{lem:classes} in Sections~\ref{sec:weight} to~\ref{sec:area}, the points of $P_1$ and $P_2$ play the roles of the first point $p$ and of the last point $s$ of a 4-separator.

\begin{proof}
For two classes $\gamma$ and $\gamma'$, let $X_1(\gamma,\gamma')$ be the maximum of $\alpha(p,\gamma')$ over all points $p\in P_1$ with $\cl(p)=\gamma$. Let $X_2(\gamma,\gamma')$ be the maximum of $\beta(s,\gamma)$ over all points $s\in P_2$ with $\cl(s)=\gamma'$. We compute $X_1$ and $X_2$ in $O(mN+m^2)$ time.

Consider the pairs $p,s$ with $\cl(p)<\cl(s)$. These pairs satisfy $p_y<s_y$, and the best value over them is the maximum of $X_1(\gamma,\gamma')+X_2(\gamma,\gamma')$ over all classes $\gamma<\gamma'$. Consider now the pairs with $\cl(p)=\cl(s)$. Since $p\neq s$ and $P$ is in general position, this class is an open interval. For each such class $\gamma$, we scan the points of $P_1\cup P_2$ in $\gamma$ by increasing $y$-coordinate. We keep the maximum of $\alpha(p,\gamma)$ over the points $p\in P_1$ already scanned. At each point $s\in P_2$, we add this maximum to $\beta(s,\gamma)$. All these scans take $O(N)$ time. The case $p_y>s_y$ is symmetric.
\end{proof}

Lemma~\ref{lem:classes} does not require $P_1$ and $P_2$ to be separated. In our applications, they are separated by a vertical line.

\section{Maximum weight rectilinear convex hull}\label{sec:weight}

In this section, we prove Theorem~\ref{thm:main} for \textsf{MaxWeightRCH}. By Theorem~\ref{thm:reduction}, we only need to compute the tables $C$, $T$ and $T'$, and the value in Equation~\eqref{eq:joinW}, for $P$ and for its reflection about the $x$-axis. We describe how to compute $C$, $T$ and the value in Equation~\eqref{eq:joinW}. The table $T'$ is computed in the same way on the rotated set $\rho(P)$.

\subsection{The table $C$}\label{sec:wC}

We write the rectangle in Equation~\eqref{eq:Cw} with prefix sums. For $p\prec q$, we obtain
\begin{equation}\label{eq:Cexp}
C(p,q)=w(p)-F(p_x,q_y)+\max_{r_x>p_x,\ r_y>p_y}\bigl\{C(r,q)+F(r_x,q_y)-F(r_x,r_y)+F(p_x,r_y)\bigr\}.
\end{equation}
Indeed, the four prefix sums count the half-open rectangle $[p_x,r_x)\times[r_y,q_y)$. The only point of $P$ on its left side is $p$, which is below $r_y$. The only point of $P$ on its lower side is $r$, which is on its right side, and the right side is not included. If $r=q$, then the four terms cancel. If $C(r,q)>-\infty$, then $r\preceq q$.

Fix $q$, a column of $C$. We visit the points $p\in P$ in decreasing $x$-coordinate, and we use a segment tree on the $y$-coordinates. When we are at the $x$-coordinate $x$, every point $r$ already visited is stored at the key $r_y$ with the value
\[
C(r,q)+F(r_x,q_y)-F(r_x,r_y)+F(x,r_y).
\]
When we reach a new point $p$, we do the following.
\begin{enumerate}[leftmargin=*]
\item We subtract $w(p)$ from all the keys $r_y>p_y$, because $w(p)$ is no longer in the additive term $F(x,r_y)=F(p_x,r_y)$.
\item If $p\prec q$, then we compute $C(p,q)$ with Equation~\eqref{eq:Cexp}, using a query for the maximum over the keys $r_y>p_y$, which gives the optimal $r$. If $p=q$, then $C(q,q)=w(q)$.
\item We insert $p$ in the segment tree, at the key $p_y$, with the value
\[
C(p,q)+F(p_x,q_y)=C(p,q)+F(p_x,q_y)-F(p_x,p_y)+F(p_x,p_y).
\]
\end{enumerate}
Each column $q$ takes $O(n\log n)$ time. Hence we can compute the table $C$ in $O(n^2\log n)$ time and $O(n^2)$ space.

\subsection{The table $T$}\label{sec:wT}

We compute the rows of $T$ in decreasing order of $p_x$, and the entries of each row in decreasing order of $q_x$. By Lemma~\ref{lem:rec}, this order is correct. Term~(A) of Equation~\eqref{eq:Tw} is a lookup in $C$. We now describe terms~(C), (D) and~(B), in this order. Terms~(C) and~(D) are subroutines that work for the current row $p$ as input. Term~(B) is the main procedure to compute $T$, which reaches all the rows $p$, and for each row executes terms~(A), (C) and~(D) over the same iteration of columns $q$.

\paragraph{Term (C).} We write the rectangle in term~(C) of Equation~\eqref{eq:Tw} with prefix sums. We obtain
\begin{equation}\label{eq:TCexp}
w(q)+F(q_x,q_y)-F(p_x,q_y)+\max_{r_x>q_x,\ r_y<q_y}\bigl\{T(p,r)+F(p_x,r_y)-F(q_x,r_y)\bigr\}.
\end{equation}
Indeed, the four prefix sums count $[p_x,q_x)\times[r_y,q_y)$. The only point of $P$ on its left side is $p$, which is below $r_y$, and the only point of $P$ on its lower side is $r$, which is to the right of $q$. If $T(p,r)>-\infty$, then $r_y>p_y$.

We visit the points $q\in P$ in decreasing $x$-coordinate, and we use a segment tree on the $y$-coordinates. When we are at the $x$-coordinate $x$, every point $r$ already visited is stored at the key $r_y$ with the value
\[
T(p,r)+F(p_x,r_y)-F(x,r_y).
\]
When we reach a new point $q$, we do the following.
\begin{enumerate}[leftmargin=*]
\item We add $w(q)$ to all the keys $r_y>q_y$, because $w(q)$ is no longer in the subtracted term $F(x,r_y)=F(q_x,r_y)$.
\item If $p\prec q$, then we query the maximum over the keys $r_y<q_y$, which gives the optimal $r$, to compute term~(C) of $T(p,q)$ in Equation~\eqref{eq:TCexp}.
\item \emph{Postprocessing:} After we compute $T(p,q)$, we insert $q$ in the segment tree, at the key $q_y$, with the value
\[
T(p,q)+F(p_x,q_y)-F(q_x,q_y).
\]
\end{enumerate}
This takes $O(n\log n)$ time per row.

\paragraph{Term (D).} When a row $r$ is complete, we store the prefix maxima of the values $T(r,s)$, $r\prec s$, in the $y$-order of $s$. To compute the row $U(p,\cdot)$, we iterate all points $r$ with $p_x<r_x$ in decreasing order of $r_x$, and for each $r$ we make a lookup in the prefix maxima to obtain $U(p,r)$, which can be done in $O(\log n)$ time by binary search (also in $O(1)$ time if for the prefix maxima we use an array indexed by the $y$-ranks). We keep the maximum of $\max\{T(r,r),U(p,r)\}$ over the points $r$ already visited with $r_y<p_y$. When we reach a new point $q$, this maximum is taken over the points $r$ with $q_x<r_x$, as required. \emph{Postprocessing:} After we compute $T(p,q)$, we add $q$ to this maximum if $q_y<p_y$.

This takes $O(n\log n)$ time per row. Building all the prefix maxima uses $O(n^2)$ time and space.

\paragraph{Term (B).} The four prefix sums for the rectangle of term~(B) count $[p_x,r_x)\times[p_y,q_y)$. The lower left corner of this rectangle is $p$, and no other point of $P$ is on its left side or on its lower side. Hence term~(B) is equal to
\begin{equation}\label{eq:acc}
F(p_x,p_y)-F(p_x,q_y)+\acc(p,q),
\end{equation}
where
\[
    \acc(p,q)=\max_{p_x<r_x<q_x,r_y<p_y}\bigl\{T(r,q)+F(r_x,q_y)-F(r_x,p_y)\bigr\}.
\]
This term is the cubic part of the algorithm of~\cite{GA21}. We compute $\acc(p,q)$ with a divide-and-conquer on the $x$-order, as follows.

Let $\Tr$ be a balanced binary tree whose leaves are the points of $P$ in $x$-order. For a node $v$ of $\Tr$, let $P_v$ be the set of points at the leaves below $v$. We store the $y$-order of every set $P_v$. This takes $O(n\log n)$ time and space. Initially, $\acc(p,q)=-\infty$ for all $p$ and $q$. We call the procedure \textsf{Rows} at the root of $\Tr$.

\medskip
\noindent \textsf{Procedure Rows}$(v)$:
\begin{enumerate}[leftmargin=*]
\item If $v$ is a leaf with point $p$, then compute row $p$ of $T$: We iterate the columns $q$ in decreasing order of $q_x$, executing the routines of terms~(C) and~(D). We visit all the columns $q$, also those with $T(p,q)=-\infty$, because the routines of terms~(C) and~(D) update their structures at every point. For each $q$ with $p\preceq q$, we compute the terms~(A), (C) and~(D) of $T(p,q)$, and using Equation~\eqref{eq:acc} we compute term~(B). For the other columns $q$, we have $T(p,q)=-\infty$. With all of these, $T(p,q)$ is complete, and then we trigger the postprocessings of terms~(C) and~(D). Then stop.
\item Let $L$ and $R$ be the sets $P_v$ of the left and right children of $v$.
\item Call \textsf{Rows} at the right child of $v$.
\item For every $q\in P$, do the following.
\begin{itemize}
\item For every $r\in R$, let $\alpha(r)=T(r,q)+F(r_x,q_y)$ if $r_x<q_x$, and $\alpha(r)=-\infty$ otherwise.
\item Compute $G^{<}$ with Lemma~\ref{lem:sweep} for $I=R$.
\item For every $p\in L$, set $\acc(p,q)\leftarrow\max\{\acc(p,q),\ G^{<}(\rank_R(p_y))-F(\lambda_R,p_y)\}$.
\end{itemize}
\item Call \textsf{Rows} at the left child of $v$.
\end{enumerate}

\begin{lemma}\label{lem:rows}
When the procedure \textsf{Rows} computes row $p$, all the rows $r$ with $p_x<r_x$ are complete, and $\acc(p,q)$ is equal to the maximum in Equation~\eqref{eq:acc} for every $q$.
\end{lemma}

\begin{proof}
The procedure visits the leaves from right to left. Hence it computes the rows in decreasing order of $p_x$. Let $r\in P$ with $p_x<r_x$, and let $v$ be the lowest common ancestor of the leaves of $p$ and $r$. Then $p\in L$ and $r\in R$ at $v$. Step~4 at $v$ is done after all the rows of $R$ are complete, and before row $p$ is computed. By Observation~\ref{obs:rank} with $I=R$ and $y=p_y$, we have $F(r_x,p_y)=F(\lambda_R,p_y)+D_R(r,\rank_R(p_y))$. Hence $G^{<}(\rank_R(p_y))-F(\lambda_R,p_y)$ is the maximum of $T(r,q)+F(r_x,q_y)-F(r_x,p_y)$ over the points $r\in R$ with $r_y<p_y$ and $r_x<q_x$. Since every point $r$ with $p_x<r_x$ is in $R$ at exactly one node $v$ with $p\in L$, the lemma follows.
\end{proof}

\begin{lemma}\label{lem:wT}
We can compute the table $T$ in $O(n^2\log^2 n)$ time and $O(n^2)$ space.
\end{lemma}

\begin{proof}
Terms~(A), (C) and~(D) take $O(n^2\log n)$ time in total. Consider a node $v$ with $m$ points. We merge the $y$-orders of $L$ and $R$ in $O(m)$ time, and we obtain $\rank_R(p_y)$ for every $p\in L$. For each $q$, Lemma~\ref{lem:sweep} takes $O(m\log m)$ time, and the updates take $O(m)$ time. Hence Step~4 takes $O(nm\log m)$ time at $v$. The sets $P_v$ of the nodes at the same depth are disjoint, and $\Tr$ has depth $O(\log n)$. Hence the total time is $O(n^2\log^2 n)$. The tables $T$ and $\acc$, the prefix maxima of term~(D) and the table $F$ use $O(n^2)$ space. The $y$-orders of the sets $P_v$ use $O(n\log n)$ space in total. The other structures are used by one sweep at a time, and they use $O(n)$ space. Hence the total space is $O(n^2)$.
\end{proof}

\subsection{The joins}\label{sec:wJ}

By Theorem~\ref{thm:reduction}, we need the value of Equation~\eqref{eq:joinW}. We use the tree $\Tr$ again. Every quadruple $(p,q,r,s)$ that satisfies Equation~\eqref{eq:sep} has $q_x<r_x$. We consider it at the lowest common ancestor $v$ of the leaves of $q$ and $r$. At this node, $q\in L$ and $r\in R$. Note that $p_x\le q_x<\lambda_R\le r_x\le s_x$, so $p\notin R$ and $s\notin L$.

Fix a node $v$. We split the quadruples into two groups, according to the order of $p_y$ and $s_y$.

\paragraph{Quadruples with $p_y<s_y$.} In this case, $p\neq q$, and
\[
W(J)=F(r_x,s_y)-F(r_x,p_y)-F(q_x,s_y)+F(q_x,p_y).
\]
Indeed, the four prefix sums count $[q_x,r_x)\times[p_y,s_y)$. The only point of $P$ on its left side is $q$, with $q_y>s_y$, and the only point of $P$ on its lower side is $p$, with $p_x<q_x$.

Let $j=\rank_L(s_y)$ and $i=\rank_R(p_y)$. By Observation~\ref{obs:rank} for $I=L$ and for $I=R$, we have $F(q_x,s_y)=F(\lambda_L,s_y)+D_L(q,j)$ and $F(r_x,p_y)=F(\lambda_R,p_y)+D_R(r,i)$. Moreover, since $s\notin L$ and $p\notin R$, we have $q_y>s_y$ if and only if $\rank_L(q_y)\ge j$, and $r_y<p_y$ if and only if $\rank_R(r_y)<i$. Hence, for fixed points $p$ and $s$ with $p_y<s_y$, the maximum of the value in Equation~\eqref{eq:joinW} over the points $q\in L$ and $r\in R$ such that $(p,q,r,s)$ satisfies Equation~\eqref{eq:sep} is $a(p,j)+b(s,i)$, where
\begin{align}
a(p,j)&=\max\bigl\{T'(p,q)+F(q_x,p_y)-D_L(q,j) : q\in L,\ p\preceq q,\ \rank_L(q_y)\ge j\bigr\}-F(\lambda_R,p_y),\label{eq:a}\\
b(s,i)&=\max\bigl\{T(r,s)+F(r_x,s_y)-D_R(r,i) : r\in R,\ r\preceq s,\ \rank_R(r_y)<i\bigr\}-F(\lambda_L,s_y).\label{eq:b}
\end{align}
The important point is that $a(p,j)$ only depends on $p$ and on the rank $j$ of $s_y$, and $b(s,i)$ only depends on $s$ and on the rank $i$ of $p_y$. For a fixed $p$, let $\alpha(q)=T'(p,q)+F(q_x,p_y)$ for every $q\in L$. Note that $\alpha(q)=-\infty$ if $p\preceq q$ does not hold, because then $T'(p,q)=-\infty$. Hence, by Lemma~\ref{lem:sweep} with $I=L$, we have $a(p,j)=G^{>}(j)-F(\lambda_R,p_y)$ for $j=0,\dots,|L|$. In the same way, for a fixed $s$, let $\alpha(r)=T(r,s)+F(r_x,s_y)$ for every $r\in R$. Then $b(s,i)=G^{<}(i)-F(\lambda_L,s_y)$ for $i=0,\dots,|R|$, by Lemma~\ref{lem:sweep} with $I=R$.

\paragraph{Quadruples with $p_y>s_y$.} In this case, $J=\emptyset$, and, for fixed points $p$ and $s$, the maximum of the value in Equation~\eqref{eq:joinW} over the points $q\in L$ and $r\in R$ such that $(p,q,r,s)$ satisfies Equation~\eqref{eq:sep} is $a_0(p,j)+b_0(s,i)$, where
\begin{align*}
a_0(p,j)&=\max\{T'(p,q) : q\in L,\ p\preceq q,\ \rank_L(q_y)\ge j\},\\
b_0(s,i)&=\max\{T(r,s) : r\in R,\ r\preceq s,\ \rank_R(r_y)<i\}.
\end{align*}
These values are given by Lemma~\ref{lem:sweep} without the terms $D_L$ and $D_R$.

\paragraph{Combining.} Let $Y_v$ be the set of $y$-coordinates of the points of $L\cup R$. For a real number $y$, the ranks $\rank_L(y)$ and $\rank_R(y)$ only depend on the class of $y$ with respect to $Y_v$. Hence we can apply Lemma~\ref{lem:classes} with $Y=Y_v$, $P_1=\{p\in P: p_x<\lambda_R\}$ and $P_2=\{s\in P: s_x\ge\lambda_R\}$. We apply it once with $\alpha=a$, $\beta=b$ and the condition $p_y<s_y$, and once with $\alpha=a_0$, $\beta=b_0$ and the condition $p_y>s_y$.

\begin{lemma}\label{lem:wJ}
We can compute the value in Equation~\eqref{eq:joinW} in $O(n^2\log^2 n)$ time and $O(n^2)$ space.
\end{lemma}

\begin{proof}
Let $v$ be a node with $m$ points. By Lemma~\ref{lem:sweep}, the values $a(p,\cdot)$, $a_0(p,\cdot)$, $b(s,\cdot)$ and $b_0(s,\cdot)$ take $O(m\log m)$ time for each $p$ and each $s$, that is, $O(nm\log m)$ time in total. By Lemma~\ref{lem:classes}, the rest takes $O(nm+m^2+n)$ time. As in Lemma~\ref{lem:wT}, the sum over all nodes of $\Tr$ is $O(n^2\log^2 n)$. The work at $v$ uses $O(nm+m^2)=O(n^2)$ space.
\end{proof}

\subsection{Reporting an optimal subset}\label{sec:report}

Every time that we compute a maximum, we also store a point or a tuple that attains it. Lemmas~\ref{lem:sweep} and~\ref{lem:classes} also give these points, and the prefix maxima of term~(D) store the point $s$ that attains them. We start from the four points of an optimal 4-separator. Then we follow the recurrences in Equations~\eqref{eq:Cw} and \eqref{eq:Tw}, and we collect the selected points as in Lemmas~\ref{lem:cases} and~\ref{lem:stair}. In case (D), we store both child endpoints, which may
coincide. If $p = q$, we report the common endpoint only once. In each step, we either go from $T$ to $C$, or we increase the $x$-coordinate of an endpoint without decreasing the other one. Hence there are $O(n)$ steps, and we report $S$ in $O(n)$ time. We do the same for $T'$ in rotated coordinates. If the reflected orientation wins, we map the reported points back to the original input.

\begin{theorem}\label{thm:weight}
\textsf{MaxWeightRCH} can be solved in $O(n^2\log^2 n)$ time and $O(n^2)$ space.
\end{theorem}

\begin{proof}
By Section~\ref{sec:wC} and Lemmas~\ref{lem:wT} and~\ref{lem:wJ}, we compute $C$, $T$, $T'$ and Equation~\eqref{eq:joinW}, for $P$ and for its reflection, in $O(n^2\log^2 n)$ time and $O(n^2)$ space. Theorem~\ref{thm:reduction} gives the optimum, and Section~\ref{sec:report} gives an optimal subset.
\end{proof}

\section{Maximum size empty rectilinear convex hull}\label{sec:empty}

In this section, we prove Theorem~\ref{thm:main} for \textsf{MaxEmptyRCH}. The recurrences in Equations~\eqref{eq:Cn} and~\eqref{eq:Tn} have the same structure as the recurrences in Equations~\eqref{eq:Cw} and~\eqref{eq:Tw}. The only difference is that the weights of the rectangles are replaced by conditions on their emptiness. We write these conditions with three thresholds.

\subsection{Thresholds}

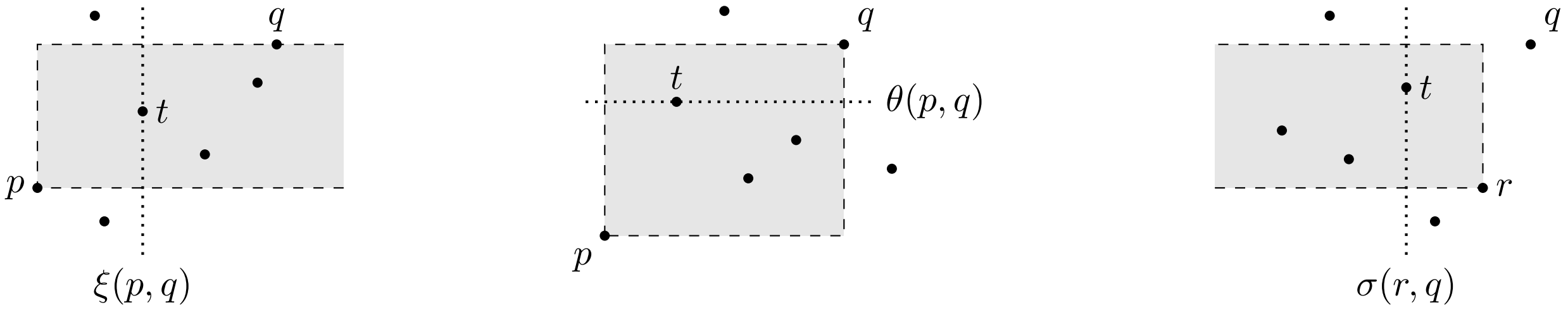
\begin{figure}[t]
\centering
\begin{tikzpicture}[scale=0.5]
\fill[gray!20] (0,1) rectangle (6.4,4);
\draw[dashed] (6.4,1)--(0,1)--(0,4)--(6.4,4);
\draw[dotted,thick] (2.2,-0.4)--(2.2,4.8); \node[below] at (2.2,-0.4) {$\xi(p,q)$};
\fill (0,1) circle (3pt); \node[left] at (0,1) {$p$};
\fill (5,4) circle (3pt); \node[above] at (5,4) {$q$};
\fill (2.2,2.6) circle (3pt); \node[right] at (2.2,2.6) {$t$};
\fill (3.5,1.7) circle (3pt);
\fill (4.6,3.2) circle (3pt);
\fill (1.2,4.6) circle (3pt);
\fill (1.4,0.3) circle (3pt);
\node at (3.2,-2.6) {(a) $\xi(p,q)$};
\end{tikzpicture}\hfill
\begin{tikzpicture}[scale=0.5]
\fill[gray!20] (0,0) rectangle (5,4);
\draw[dashed] (0,0) rectangle (5,4);
\draw[dotted,thick] (-0.4,2.8)--(5.6,2.8); \node[right] at (5.6,2.8) {$\theta(p,q)$};
\fill (0,0) circle (3pt); \node[below left] at (0,0) {$p$};
\fill (5,4) circle (3pt); \node[above right] at (5,4) {$q$};
\fill (1.5,2.8) circle (3pt); \node[above] at (1.5,2.8) {$t$};
\fill (3,1.2) circle (3pt);
\fill (4,2) circle (3pt);
\fill (6,1.4) circle (3pt);
\fill (2.5,4.7) circle (3pt);
\node at (2.5,-2.6) {(b) $\theta(p,q)$};
\end{tikzpicture}\hfill
\begin{tikzpicture}[scale=0.5]
\fill[gray!20] (-0.6,1) rectangle (5,4);
\draw[dashed] (-0.6,1)--(5,1)--(5,4)--(-0.6,4);
\draw[dotted,thick] (3.4,-0.4)--(3.4,4.8); \node[below] at (3.4,-0.4) {$\sigma(r,q)$};
\fill (5,1) circle (3pt); \node[right] at (5,1) {$r$};
\fill (6,4) circle (3pt); \node[above right] at (6,4) {$q$};
\fill (3.4,3.1) circle (3pt); \node[right] at (3.4,3.1) {$t$};
\fill (0.8,2.2) circle (3pt);
\fill (2.2,1.6) circle (3pt);
\fill (4,0.3) circle (3pt);
\fill (1.8,4.6) circle (3pt);
\node at (2.7,-2.6) {(c) $\sigma(r,q)$};
\end{tikzpicture}
\caption{The thresholds of Definition~\ref{def:thr}. In each panel, the gray region is the open region where the threshold looks for points of $P$, and $t$ is the point of $P$ that defines the threshold. (a)~$\xi(p,q)$ is the $x$-coordinate of the leftmost point of $P$ in $(p_x,\infty)\times(p_y,q_y)$. (b)~$\theta(p,q)$ is the $y$-coordinate of the highest point of $P(p,q)$. (c)~$\sigma(r,q)$ is the $x$-coordinate of the rightmost point of $P$ in $(-\infty,r_x)\times(r_y,q_y)$.}
\label{fig:thr}
\end{figure}

\begin{definition}\label{def:thr}
Let $p,q,r\in P$ (see Figure~\ref{fig:thr}).
\begin{itemize}[leftmargin=*]
\item For $p_y<q_y$, let $\xi(p,q)$ be the smallest $x$-coordinate of a point $t\in P$ with $p_x<t_x$ and $p_y<t_y<q_y$, or $\infty$ if there is no such point.
\item For $p\prec q$, let $\theta(p,q)$ be the largest $y$-coordinate of a point of $P(p,q)$, or $-\infty$ if $P(p,q)=\emptyset$.
\item For $r\preceq q$, let $\sigma(r,q)$ be the largest $x$-coordinate of a point $t\in P$ with $t_x<r_x$ and $r_y<t_y<q_y$, or $-\infty$ if there is no such point.
\end{itemize}
\end{definition}

\begin{figure}[t]
\centering
\begin{tikzpicture}[scale=0.45]
\fill[gray!20] (1.5,1.5) rectangle (4,4); \draw[dashed] (1.5,1.5) rectangle (4,4);
\draw[very thick] (4,1.5)--(4,4)--(6,4);
\draw[dotted,thick] (0.4,-0.4)--(0.4,4.7); \node[below] at (0.4,-0.4) {$\sigma(r,q)$};
\fill (1.5,0) circle (3pt); \node[below right] at (1.5,0) {$p$};
\fill (4,1.5) circle (3pt); \node[right] at (4,1.5) {$r$};
\fill (6,4) circle (3pt); \node[above] at (6,4) {$q$};
\fill (0.4,2.8) circle (3pt); \node[left] at (0.4,2.8) {$t$};
\fill (3,0.6) circle (3pt);
\node at (3,-2.9) {(1)};
\end{tikzpicture}\hfill
\begin{tikzpicture}[scale=0.45]
\fill[gray!20] (0,1.5) rectangle (2.5,4); \draw[dashed] (0,1.5) rectangle (2.5,4);
\draw[very thick] (0,1.5)--(2.5,1.5)--(2.5,0.3);
\draw[dotted,thick] (3.6,-0.4)--(3.6,4.7); \node[below] at (3.6,-0.4) {$\xi(p,q)$};
\fill (0,1.5) circle (3pt); \node[left] at (0,1.5) {$p$};
\fill (6,4) circle (3pt); \node[above] at (6,4) {$q$};
\fill (2.5,0.3) circle (3pt); \node[right] at (2.5,0.3) {$r$};
\fill (3.6,2.6) circle (3pt); \node[right] at (3.6,2.6) {$t$};
\fill (4.8,3.2) circle (3pt);
\node at (3,-2.9) {(2)};
\end{tikzpicture}\hfill
\begin{tikzpicture}[scale=0.45]
\draw[gray] (0,0) rectangle (4,4);
\fill[gray!20] (0,2.8) rectangle (4,4); \draw[dashed] (0,2.8) rectangle (4,4);
\draw[very thick] (4,4)--(4,2.8)--(5.5,2.8);
\draw[dotted,thick] (-0.4,1.8)--(6.2,1.8); \node[below] at (5.6,1.8) {$\theta(p,q)$};
\fill (0,0) circle (3pt); \node[below left] at (0,0) {$p$};
\fill (4,4) circle (3pt); \node[above] at (4,4) {$q$};
\fill (5.5,2.8) circle (3pt); \node[right] at (5.5,2.8) {$r$};
\fill (2,1.8) circle (3pt); \node[above] at (2,1.8) {$t$};
\fill (1,0.8) circle (3pt);
\node at (3,-2.9) {(3)};
\end{tikzpicture}\hfill
\begin{tikzpicture}[scale=0.45]
\fill[gray!20] (0,0) rectangle (4,3.5); \draw[dashed] (0,0) rectangle (4,3.5);
\fill (0,0) circle (3pt); \node[below left] at (0,0) {$p$};
\fill (4,3.5) circle (3pt); \node[above right] at (4,3.5) {$q$};
\fill (5.2,1.5) circle (3pt);
\fill (2,4.4) circle (3pt);
\fill (1.6,-0.6) circle (3pt);
\node at (2.4,-2.9) {(4)};
\end{tikzpicture}
\caption{The four facts of Observation~\ref{obs:thr}. In each panel, the gray open rectangle is the one whose emptiness is tested, and it contains no point of $P$. In panels (1)--(3), the thick polyline is part of the boundary of the rectilinear convex hull: $r$, $(r_x,q_y)$, $q$ in~(1); $p$, $(r_x,p_y)$, $r$ in~(2); and $q$, $(q_x,r_y)$, $r$ in~(3). (1)~For Equation~\eqref{eq:Cn}: the point $t$ that defines $\sigma(r,q)$ is to the left of $p$. (2)~For term~(B): $r$ is to the left of the point $t$ that defines $\xi(p,q)$. (3)~For term~(C): $r$ is above the point $t$ that defines $\theta(p,q)$; the thin rectangle is $B(p,q)$. (4)~For term~(D): $B(p,q)$ contains no point of $P$, so $\theta(p,q)=-\infty$.}
\label{fig:obsthr}
\end{figure}
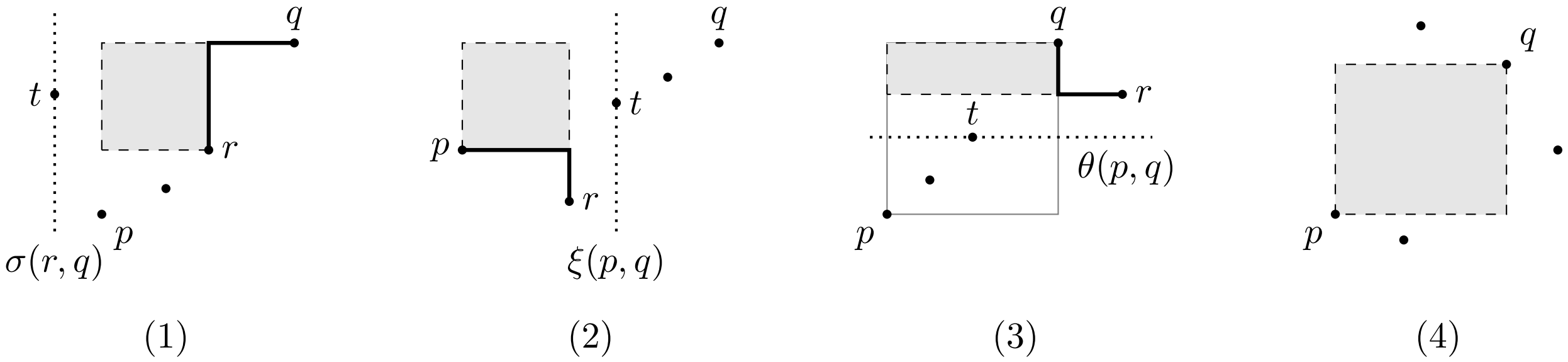

The following observation replaces the function $\Phi$ by the use of the thresholds of Definition~\ref{def:thr}. Namely, fact~1 is for Equation~\eqref{eq:Cn}, and facts~2, 3, and~4 are for the terms~(B), (C), and~(D) of Equation~\eqref{eq:Tn}, respectively. Once the thresholds are computed, as shown in Lemma~\ref{lem:thr} in $O(n^2\log n)$ time, the function $\Phi$ in Equations~\eqref{eq:Cn} and~\eqref{eq:Tn} can be evaluated in constant time. Figure~\ref{fig:obsthr} illustrates the four facts.

\begin{observation}\label{obs:thr}
Let $p,q,r\in P$. Since $P$ is in general position, the following facts hold.
\begin{enumerate}[leftmargin=*]
\item If $p\prec r\preceq q$, then $\Phi((p_x,r_x)\times(r_y,q_y))$ holds if and only if $\sigma(r,q)<p_x$.
\item If $p\prec q$ and $r\in(p_x,q_x)\times(-\infty,p_y)$, then $\Phi((p_x,r_x)\times(p_y,q_y))$ holds if and only if $r_x<\xi(p,q)$.
\item If $p\prec q$ and $r\in(q_x,\infty)\times(p_y,q_y)$, then $\Phi((p_x,q_x)\times(r_y,q_y))$ holds if and only if $r_y>\theta(p,q)$.
\item If $p\prec q$, then $\Phi(B(p,q))$ holds if and only if $\theta(p,q)=-\infty$.
\end{enumerate}
\end{observation}

\begin{proof}
For the first fact, note that the rectangle contains a point of $P$ if and only if there is a point $t$ with $t_x<r_x$ and $r_y<t_y<q_y$ such that $t_x>p_x$. The point $p$ is not such a point, because $p_y<r_y$. For the second fact, note that $r$ is not in the horizontal strip $p_y<y<q_y$. For the third fact, note that the rectangle is contained in $B(p,q)$. The fourth fact follows from the definition of $\theta$.
\end{proof}

\begin{lemma}\label{lem:thr}
We can compute the values $\xi(p,q)$ for all $p,q\in P$ with $p_y<q_y$, the values $\theta(p,q)$ for all $p\prec q$, and the values $\sigma(r,q)$ for all $r\preceq q$, in $O(n^2\log n)$ time and $O(n^2)$ space.
\end{lemma}

\begin{proof}
For $\xi$, fix $p$, and visit the points $q$ with $q_y>p_y$ in increasing $y$-coordinate. Then $\xi(p,q)$ is the smallest $x$-coordinate larger than $p_x$ among the points visited before $q$. We also store the point that defines $\xi(p,q)$, if it exists. This takes $O(n)$ time for each $p$.

For $\theta$, fix $p$, and visit the points $q$ with $q_x>p_x$ in increasing $x$-coordinate. We use a balanced binary search tree ordered by $y$-coordinate. When we reach a new point $q$, we do the following. If $q_y>p_y$, then $\theta(p,q)$ is the predecessor of $q_y$ in the tree, or $-\infty$ if there is no predecessor. Then, if $q_y>p_y$, we insert $q$ in the tree. Hence the tree contains the points already visited above the line $y=p_y$. This takes $O(n\log n)$ time for each $p$.

For $\sigma$, fix $q$, and visit the points $r$ in increasing $x$-coordinate. We use a segment tree on the $y$-coordinates. When we reach a new point $r$, we do the following: If $r\preceq q$, then $\sigma(r,q)$ is the maximum over the keys in $(r_y,q_y)$, or $-\infty$ if these keys store no value. Then we store $r_x$ at the key $r_y$. This takes $O(n\log n)$ time for each $q$.
\end{proof}

\subsection{The tables $C$ and $T$}\label{sec:eCT}

\paragraph{Table $C$.} Fix $q$, a column of $C$. By Equation~\eqref{eq:Cn} and Observation~\ref{obs:thr}, a point $r$ is a candidate for $C(p,q)$ if and only if $r_y>p_y$, $\sigma(r,q)<p_x<r_x$ and $C(r,q)>-\infty$. We set $C(q,q)=1$, and we visit the points $p\prec q$ in decreasing $y$-coordinate. We use a segment tree on the $x$-order of $P$. Every node of this tree stores a number, which is initially $-\infty$. We do the following:
After we compute $C(r,q)$, also for $r=q$, we consider the $O(\log n)$ nodes that cover the points with $x$-coordinate in $(\sigma(r,q),r_x)$. At each of these nodes, we replace the stored number by its maximum with $C(r,q)$.
To compute $C(p,q)$, we take the maximum of the numbers stored on the path from the root to the leaf of $p$, and we add $1$.
This is correct, because the points $r$ with $r_y>p_y$ are exactly the points already visited. This takes $O(n\log n)$ time for each column $q$, and $O(n^2\log n)$ time in total.

\paragraph{Table $T$, term (C).} In row $p$, we use a segment tree on the $y$-coordinates. For every point $r$ already visited in the iteration of the columns $q$, we store the value $T(p,r)$ at the key $r_y$. By Observation~\ref{obs:thr}, term~(C) of $T(p,q)$ is $1$ plus the maximum over the keys in $(\max\{p_y,\theta(p,q)\},q_y)$. 

\paragraph{Table $T$, term (D).} We compute it as in Section~\ref{sec:wT}, and we use it only if $p=q$ or $\theta(p,q)=-\infty$.

\paragraph{Table $T$, term (B).} We redefine $\acc(p,q)$ for this section as
\[
\acc(p,q)=\max\bigl\{\,T(r,q) : p_x<r_x<\min\{q_x,\xi(p,q)\},\ r_y<p_y\,\bigr\}.
\]
By Equation~\eqref{eq:Tn} and Observation~\ref{obs:thr}, term~(B) of $T(p,q)$ is $1+\acc(p,q)$. The following lemma shows that the condition $r_y<p_y$ in the definition of $\acc(p,q)$ is not needed.

\begin{lemma}\label{lem:noy}
Let $p\prec q$, and let $r\in P$ with $r\preceq q$ and $p_x<r_x<\min\{q_x,\xi(p,q)\}$. Then $r_y<p_y$.
\end{lemma}

\begin{proof}
Since $r\preceq q$ and $r_x<q_x$, we have $r\prec q$, so $r_y<q_y$. Since $p_x<r_x<\xi(p,q)$, the definition of $\xi(p,q)$ implies that $r_y\notin(p_y,q_y)$. Since $P$ is in general position, $r_y\neq p_y$. Hence $r_y<p_y$.
\end{proof}

If $T(r,q)>-\infty$, then $r\preceq q$. Hence, by Lemma~\ref{lem:noy}, we have
\[
\acc(p,q)=\max\bigl\{\,T(r,q) : p_x<r_x<\min\{q_x,\xi(p,q)\}\,\bigr\}.
\]
Note that $\min\{q_x,\xi(p,q)\}$ is the $x$-coordinate of a point of $P$: either $q$, or the point that defines $\xi(p,q)$, which we store in Lemma~\ref{lem:thr}. Let $\pi(p,q)$ be the position of this point in the $x$-order of $P$, counted from $0$.

We use the \textsf{Procedure Rows} of Section~\ref{sec:wT} with two changes. In Step~1, we compute term~(B) as $1+\acc(p,q)$, instead of using Equation~\eqref{eq:acc}. Step~4 is replaced by the following one.
\begin{enumerate}[leftmargin=*,start=4]
\item Let $r_1,\dots,r_{|R|}$ be the points of $R$ in increasing $x$-order, and let $i_R$ be the position of $r_1$ in the $x$-order of $P$. For every $q\in P$, do the following.
\begin{itemize}
\item We compute the prefix maxima $M_q(0)=-\infty$ and $M_q(k)=\max\{M_q(k-1),T(r_k,q)\}$ for $k=1,\dots,|R|$.
\item For every $p\in L$ with $p\prec q$, let $k(p,q)=\min\{|R|,\max\{0,\pi(p,q)-i_R\}\}$. We set 
\[
\acc(p,q)\leftarrow\max\{\acc(p,q),M_q(k(p,q))\}.\]
\end{itemize}
\end{enumerate}
This new Step~4 is correct for the following reason. Since $R$ is consecutive in the $x$-order of $P$, the value $k(p,q)$ is the number of points of $R$ with $x$-coordinate smaller than $\min\{q_x,\xi(p,q)\}$. Moreover, every point $r\in R$ satisfies $p_x<r_x$. Hence the points $r\in R$ with $p_x<r_x<\min\{q_x,\xi(p,q)\}$ are exactly $r_1,\dots,r_{k(p,q)}$, and $M_q(k(p,q))$ is the maximum of $T(r,q)$ over these points. As in Lemma~\ref{lem:rows}, every point $r$ with $p_x<r_x$ is in $R$ at exactly one node $v$ with $p\in L$, so $\acc(p,q)$ is complete when \textsf{Rows} computes row $p$.

Note that the new Step~4 does not use Lemma~\ref{lem:sweep}. In \textsf{MaxEmptyRCH}, the points have no weights, so there are no prefix sums $F$, and we do not need the values $\alpha(r)$ and $G^{<}$. Moreover, by Lemma~\ref{lem:noy}, we do not need a sweep in $y$-order either. The value $M_q(k(p,q))$ plays the role of $G^{<}(\rank_R(p_y))-F(\lambda_R,p_y)$ in Section~\ref{sec:wT}.

The prefix maxima take $O(|R|)$ time, and the updates take $O(|L|)$ time. Hence the new Step~4 takes $O(m)$ time for each $q$, that is, $O(nm)$ time at a node with $m$ points.

Terms~(C) and~(D) take $O(n\log n)$ time per row. The sets $P_v$ of the nodes of $\Tr$ at the same depth are disjoint, and $\Tr$ has depth $O(\log n)$. Hence the new Step~4 takes $O(n^2\log n)$ time in total, and we can compute the table $T$ in $O(n^2\log n)$ time and $O(n^2)$ space.

\subsection{The joins}\label{sec:eJ}

By Theorem~\ref{thm:reduction}, we need the value in Equation~\eqref{eq:joinN}. As in Section~\ref{sec:wJ}, we fix a node $v$ of $\Tr$ with children sets $L$ and $R$, and we consider the quadruples with $q\in L$ and $r\in R$. We need two new thresholds, which only depend on the points of $L$ and of $R$.
\begin{itemize}[leftmargin=*]
\item For $q\in L$ and $p\in P$, let $\sigma_L(q,p)$ be the smallest $y$-coordinate of a point $t\in L$ with $q_x<t_x$ and $p_y<t_y$, or $\infty$ if there is no such point.
\item For $r\in R$ and $s\in P$, let $\tau_R(r,s)$ be the largest $y$-coordinate of a point $t\in R$ with $t_x<r_x$ and $t_y<s_y$, or $-\infty$ if there is no such point.
\end{itemize}

\begin{lemma}\label{lem:Jempty}
Let $q\in L$ and $r\in R$, and let $p,s\in P$ with $p_x\le q_x$, $s_x\ge r_x$ and $p_y<s_y$. Then $\Phi(J)$ holds if and only if $s_y<\sigma_L(q,p)$ and $p_y>\tau_R(r,s)$.
\end{lemma}

\begin{proof}
Since $L$ and $R$ are consecutive in the $x$-order of $P$, the points of $P$ with $x$-coordinate between $q_x$ and $r_x$ are the points of $L$ to the right of $q$ and the points of $R$ to the left of $r$. A point $t\in L$ to the right of $q$ is in $J$ if and only if $p_y<t_y<s_y$. Such a point exists if and only if $\sigma_L(q,p)<s_y$. Note that $\sigma_L(q,p)\neq s_y$, because $s\notin L$. The argument for $R$ is symmetric.
\end{proof}

Now we combine the conditions. For $p\preceq q$ with $q\in L$, let $\kappa(p,q)=\min\{q_y,\sigma_L(q,p)\}$. For $r\preceq s$ with $r\in R$, let $\mu(r,s)=\max\{r_y,\tau_R(r,s)\}$. Consider the quadruples with $p_y<s_y$. By Equation~\eqref{eq:sep} and Lemma~\ref{lem:Jempty}, such a quadruple is valid in Equation~\eqref{eq:joinN} if and only if
\[
p\preceq q,\qquad r\preceq s,\qquad s_y<\kappa(p,q),\qquad p_y>\mu(r,s).
\]
Note that $\kappa(p,q)$ is the $y$-coordinate of a point of $L$, and that $\mu(r,s)$ is the $y$-coordinate of a point of $R$. Let $j=\rank_L(s_y)$ and $i=\rank_R(p_y)$. Since $s\notin L$ and $p\notin R$, we have $s_y<\kappa(p,q)$ if and only if $j\le\rank_L(\kappa(p,q))$, and $p_y>\mu(r,s)$ if and only if $i>\rank_R(\mu(r,s))$. Hence the best value for these quadruples is the maximum of $a(p,j)+b(s,i)$, where
\begin{equation}\label{eq:abempty}
\begin{aligned}
a(p,j)&=\max\bigl\{T'(p,q) : q\in L,\ p\preceq q,\ \rank_L(\kappa(p,q))\ge j\bigr\},\\
b(s,i)&=\max\bigl\{T(r,s) : r\in R,\ r\preceq s,\ \rank_R(\mu(r,s))<i\bigr\}.
\end{aligned}
\end{equation}
For a fixed $p$, we compute $\sigma_L(q,p)$ for all $q\in L$ with one scan of $L$ from right to left. This takes $O(m)$ time. Then we obtain the values $a(p,j)$, $j=0,\dots,|L|$, with suffix maxima in $O(m)$ time. We compute the values $b(s,\cdot)$ in the same way. The quadruples with $p_y>s_y$ have $J=\emptyset$. We handle them with the values $a_0$ and $b_0$ of Section~\ref{sec:wJ}, which we also compute with suffix and prefix maxima in $O(m)$ time. Finally, we apply Lemma~\ref{lem:classes} as in Section~\ref{sec:wJ}.

\begin{lemma}\label{lem:eJ}
We can compute the value in Equation~\eqref{eq:joinN} in $O(n^2\log n)$ time and $O(n^2)$ space.
\end{lemma}

\begin{proof}
At a node $v$ with $m$ points, the values $a$, $b$, $a_0$ and $b_0$ take $O(nm)$ time, and Lemma~\ref{lem:classes} takes $O(nm+m^2+n)$ time. The sum over all nodes of $\Tr$ is $O(n^2\log n)$.
\end{proof}

\begin{theorem}\label{thm:empty}
\textsf{MaxEmptyRCH} can be solved in $O(n^2\log n)$ time and $O(n^2)$ space.
\end{theorem}

\begin{proof}
By Lemma~\ref{lem:thr}, Section~\ref{sec:eCT}, and Lemma~\ref{lem:eJ}, we compute $C$, $T$, $T'$ and the value in Equation~\eqref{eq:joinN}, for $P$ and for its reflection, in $O(n^2\log n)$ time and $O(n^2)$ space. Theorem~\ref{thm:reduction} gives the optimum, and we report an optimal subset as in Section~\ref{sec:report}.
\end{proof}

\section{Maximum area empty rectilinear convex hull}\label{sec:area}

In this section, we prove Theorem~\ref{thm:main} for \textsf{MaxAreaRCH}. The emptiness conditions in Equations~\eqref{eq:Ca} and~\eqref{eq:Ta} are the same as in Equations~\eqref{eq:Cn} and~\eqref{eq:Tn}, so we can use Observation~\ref{obs:thr} and Lemma~\ref{lem:thr}. The difference is that the area of a rectangle is a product of coordinates. Hence a maximum over $r$ becomes a maximum of linear functions. For this reason, we replace the maxima of numbers of Section~\ref{sec:empty} by the structure of Lemma~\ref{lem:lines}. For the joins, we use Lemma~\ref{lem:dom}.

\subsection{The tables $C$ and $T$}

\paragraph{Table $C$.} Fix $q$, a column of $C$. As in Section~\ref{sec:eCT}, a point $r$ is a candidate for $C(p,q)$ if and only if $r_y>p_y$, $\sigma(r,q)<p_x<r_x$, and $C(r,q)>-\infty$. Note that the contribution of $r$ is the value at $x=p_x$ of the line
\[
\ell_r(x)=C(r,q)+(r_x-x)(q_y-r_y).
\]
We use the segment tree on the $x$-order of $P$ of Section~\ref{sec:eCT}, but now every node stores the line set of Lemma~\ref{lem:lines} on the $x$-coordinates of the points below the node. We initialize $C(q, q) = 0$. For each computed finite value $C(r, q)$, including $r = q$, we insert $\ell_r$ at the $O(\log n)$ canonical nodes for the open interval $(\sigma(r,q),r_x)$. Then $C(p,q)$ is the maximum of the values at $p_x$ reported by the nodes on the path from the root to the leaf of $p$. Each insertion and each query takes $O(\log^2 n)$ time. Hence we can compute the table $C$ in overall $O(n^2\log^2 n)$ time. The structures for one column use $O(n\log n)$ space, and we remove them after the column.

\paragraph{Table $T$, term (C).} In row $p$, the contribution of a candidate $r$ to term~(C) of $T(p,q)$ is
\[
(q_x-p_x)(q_y-r_y)+T(p,r)=q_yz+g_r(z),\quad\text{where } z=q_x-p_x \text{ and } g_r(z)=T(p,r)-r_yz.
\]
We use a segment tree on the $y$-order of $P$, where every node stores a line set of Lemma~\ref{lem:lines}, whose query values are $t_x-p_x$ for all points $t\in P$ with $p_x<t_x$. These query values form one sorted array, which we build once for row $p$ and share among all the nodes. A node $v$ stores the lines $g_r$ of the points $r$ already visited whose leaf is below $v$. Hence the structures of one row use $O(n\log n)$ space. After we compute $T(p,r)$, we insert the line $g_r$ at each node on the path from the leaf of $r_y$ to the root. To compute term~(C) of $T(p,q)$, we query at $z=q_x-p_x$ the $O(\log n)$ nodes that cover the keys in $(\max\{p_y,\theta(p,q)\},q_y)$ to obtain a point $r$ maximizing $g_r(z)$. To this value we add $q_yz=q_y(q_x-p_x)$ to obtain term~(C) of $T(p,q)$. This takes $O(n\log^2 n)$ time per row.

\paragraph{Table $T$, term (D).} We compute it as in Section~\ref{sec:wT}, with the term $(q_x-p_x)(q_y-p_y)$ of Equation~\eqref{eq:Ta} replacing the equivalent term $W(\{p,q\})+W(B(p,q))$ of Equation~\eqref{eq:Tw}. We use it only if $p=q$ or $\theta(p,q)=-\infty$.

\paragraph{Table $T$, term (B).} The contribution of a candidate $r$ to term~(B) of $T(p,q)$ is
\[
(r_x-p_x)(q_y-p_y)+T(r,q)=h_r(z)-p_xz,\quad\text{where } z=q_y-p_y \text{ and } h_r(z)=T(r,q)+r_xz.
\]
As in Section~\ref{sec:eCT}, the candidates are the points $r$ with $r_x>p_x$, $r_y<p_y$ and $r_x<\min\{q_x,\xi(p,q)\}$. We redefine $\acc(p,q)$ for this section as
\[
\acc(p,q)=\max\bigl\{\,(r_x-p_x)(q_y-p_y)+T(r,q) : p_x<r_x<\min\{q_x,\xi(p,q)\},\ r_y<p_y\,\bigr\}.
\]
By Equation~\eqref{eq:Ta} and Observation~\ref{obs:thr}, term~(B) of $T(p,q)$ is $\acc(p,q)$. If $T(r,q)>-\infty$, then $r\preceq q$. Hence, by Lemma~\ref{lem:noy}, we have
\[
\acc(p,q)=\max\bigl\{\,(r_x-p_x)(q_y-p_y)+T(r,q) : p_x<r_x<\min\{q_x,\xi(p,q)\}\,\bigr\}.
\]
We use the \textsf{Procedure Rows} of Section~\ref{sec:wT} with two changes. In Step~1, we compute term~(B) as $\acc(p,q)$, instead of using Equation~\eqref{eq:acc}. Step~4 is replaced by the following one.
\begin{enumerate}[leftmargin=*,start=4]
\item Let $r_1,\dots,r_{|R|}$, $i_R$ and $k(p,q)$ be as in Section~\ref{sec:eCT}. For every $q\in P$, do the following: We use a line set of Lemma~\ref{lem:lines}, whose query values are $q_y-p_y$ for all points $p\in L$ with $p\prec q$, and which is initially empty. We put every point $p\in L$ with $p\prec q$ into a bucket with index $k(p,q)$. Then, for $k=0,1,\dots,|R|$, we do the following:
\begin{itemize}
\item For every point $p$ in the bucket with index $k$, we query the line set at $z=q_y-p_y$ to obtain a point $r$ maximizing $h_r(z)$. From this value we subtract $p_xz=p_x(q_y-p_y)$ to obtain a value $M$, and we set $\acc(p,q)\leftarrow\max\{\acc(p,q),M\}$. If the line set is empty, then $M=-\infty$.
\item If $k<|R|$ and $T(r_{k+1},q)>-\infty$, then we insert the line $h_{r_{k+1}}$ in the line set.
\end{itemize}
\end{enumerate}
This new Step~4 is correct for the following reason. When we query for a point $p$, the line set contains the lines $h_r$ of the points $r\in\{r_1,\dots,r_{k(p,q)}\}$ with $T(r,q)>-\infty$. As in Section~\ref{sec:eCT}, the points $r_1,\dots,r_{k(p,q)}$ are exactly the points $r\in R$ with $p_x<r_x<\min\{q_x,\xi(p,q)\}$. Hence $M$ is the maximum of the contributions of these points to term~(B) of $T(p,q)$. As in Lemma~\ref{lem:rows}, $\acc(p,q)$ is complete when \textsf{Rows} computes row $p$.

Note that the sorted order of the values $q_y-p_y$, $p\in L$, is the reverse of the $y$-order of $L$. Hence we do not need to sort them for each $q$. The buckets take $O(m)$ time, and the line set receives at most $|R|$ insertions and $|L|$ queries, each in $O(\log m)$ time. Hence this Step~4 takes $O(m\log m)$ time for each $q$.

\begin{lemma}\label{lem:aT}
We can compute the tables $C$, $T$ and $T'$ for \textsf{MaxAreaRCH} in $O(n^2\log^2 n)$ time and $O(n^2)$ space.
\end{lemma}

\begin{proof}
By Lemma~\ref{lem:thr}, the thresholds take $O(n^2\log n)$ time. The table $C$ and terms~(A), (C) and~(D) take $O(n^2\log^2 n)$ time. As in Lemma~\ref{lem:wT}, Step~4 at a node with $m$ points takes $O(nm\log m)$ time, and the sum over all nodes is $O(n^2\log^2 n)$. At any moment, the structures of Lemma~\ref{lem:lines} that we keep have size $O(n\log n)$.
\end{proof}

\subsection{The joins}

From Theorem~\ref{thm:reduction}, we need the value in Equation~\eqref{eq:joinA}. We fix a node 
$v$ of $\Tr$ with children sets $L$ and $R$, and we consider the quadruples with $q\in L$ and $r\in R$. If $p_y>s_y$, then $J=\emptyset$, and we handle these quadruples as in Section~\ref{sec:eJ}. Consider now the quadruples with $p_y<s_y$. In this case, the area of $J$ couples the four points, and ranks are not enough. Instead, we define two sets of items, one for the left part and one for the right part. Let $\kappa(p,q)$ and $\mu(r,s)$ be as in Section~\ref{sec:eJ}.
\begin{itemize}[leftmargin=*]
\item For every $q\in L$ and every $p\in P$ with $p\prec q$ and $T'(p,q)>-\infty$, the set $\mathcal A$ has an item $a=(p,q)$. It has value $\varphi(a)=T'(p,q)+q_xp_y$ and vector $u(a)=(p_y,q_x)$.
\item For every $r\in R$ and every $s\in P$ with $r\prec s$ and $T(r,s)>-\infty$, the set $\mathcal B$ has an item $b=(r,s)$. It has value $\beta(b)=T(r,s)+r_xs_y$ and vector $v(b)=(-r_x,-s_y)$.
\end{itemize}

\begin{lemma}\label{lem:areaItems}
Let $q\in L$, $r\in R$ and $p,s\in P$ with $p_y<s_y$, and assume that $T'(p,q)>-\infty$ and $T(r,s)>-\infty$. Then $(p,q,r,s)$ satisfies Equation~\eqref{eq:sep} and $\Phi(J)$ holds if and only if $a=(p,q)\in\mathcal A$, $b=(r,s)\in\mathcal B$,
\[
p_y<s_y<\kappa(p,q)\quad\text{and}\quad\mu(r,s)<p_y.
\]
In this case,
\[
T'(p,q)+T(r,s)+\Area(J)=\varphi(a)+\beta(b)+\langle u(a),v(b)\rangle.
\]
\end{lemma}

\begin{proof}
By the definitions of $\kappa$ and $\mu$, the conditions $s_y<\kappa(p,q)$ and $\mu(r,s)<p_y$ are equivalent to the four conditions $s_y<q_y$, $s_y<\sigma_L(q,p)$, $r_y<p_y$, and $p_y>\tau_R(r,s)$. By Lemma~\ref{lem:Jempty}, the conditions on $\sigma_L$ and $\tau_R$ are equivalent to $\Phi(J)$. The other conditions of Equation~\eqref{eq:sep} are $p\preceq q$, $r\preceq s$, and $q_x<r_x$. The last one holds because $q\in L$ and $r\in R$. If $p\preceq q$ and $p_y<s_y<q_y$, then $p\prec q$. If $r\preceq s$ and $r_y<p_y<s_y$, then $r\prec s$. Hence the items exist exactly when these conditions hold. Finally,
\[
\Area(J)=(r_x-q_x)(s_y-p_y)=r_xs_y+q_xp_y-r_xp_y-q_xs_y,
\]
and $-r_xp_y-q_xs_y=\langle u(a),v(b)\rangle$.
\end{proof}

For every item $a=(p,q)\in\mathcal A$, let
\[
G(a)=\max\bigl\{\,\beta(b)+\langle u(a),v(b)\rangle : b=(r,s)\in\mathcal B,\ p_y<s_y<\kappa(p,q),\ \mu(r,s)<p_y\,\bigr\}.
\]
By Lemma~\ref{lem:areaItems}, the maximum in Equation~\eqref{eq:joinA} over the quadruples at $v$ with $p_y<s_y$ is the maximum of $\varphi(a)+G(a)$ over all $a\in\mathcal A$. The condition $p_y<s_y<\kappa(p,q)$ is a range condition on $s_y$, and we handle it with a segment tree~\cite{PS85}. The condition $\mu(r,s)<p_y$ is a dominance condition, and we handle it with Lemma~\ref{lem:dom} for $d=1$. Let $N=|\mathcal A|+|\mathcal B|$.

We sort $\mathcal B$ by $s_y$, and we consider a complete binary tree $\mathcal S$ whose leaves are the items of $\mathcal B$ in this order. For a node $w$ of $\mathcal S$, let $\mathcal B_w$ be the set of items at the leaves below $w$. Fix an item $a=(p,q)\in\mathcal A$. The items $b=(r,s)$ with $p_y<s_y<\kappa(p,q)$ are the items at a contiguous interval of leaves of $\mathcal S$. Since several items can have the same $s_y$, the first leaf of this interval is the first leaf with $s_y>p_y$, and the interval ends before the first leaf with $s_y\ge\kappa(p,q)$. We find both positions once per item $a$ by binary search in
$O(\log N)$ time, using the position past the last leaf if necessary. If the interval is empty, we set $G(a) = - \infty$. Hence there is a set of $O(\log N)$ nodes $w$ of $\mathcal S$, which we call the \emph{canonical nodes} of $a$, such that the sets $\mathcal B_w$ are pairwise disjoint and their union is the set of items $b$ with $p_y<s_y<\kappa(p,q)$~\cite{PS85}. Moreover, $a$ has at most two canonical nodes at each level of $\mathcal S$, and we can find them in $O(1)$ time for each level, with simple arithmetic on the positions of the leaves. For a node $w$, let $\mathcal A_w$ be the set of items $a$ such that $w$ is a canonical node of $a$. Then
\[
G(a)=\max\{\,G_w(a) : w \text{ is a canonical node of } a\,\},
\]
where
\[
G_w(a)=\max\bigl\{\,\beta(b)+\langle u(a),v(b)\rangle : b=(r,s)\in\mathcal B_w,\ \mu(r,s)<p_y\,\bigr\}.
\]
For every node $w$, we compute $G_w(a)$ for all $a\in\mathcal A_w$ with Lemma~\ref{lem:dom} for $\mathcal A_w$, $\mathcal B_w$ and $d=1$. The key of $a=(p,q)$ is $-p_y$, and the key of $b=(r,s)$ is $-\mu(r,s)$. Note that $-p_y<-\mu(r,s)$ if and only if $\mu(r,s)<p_y$.

We process the levels of $\mathcal S$ one after the other. For a fixed level, we find the canonical nodes at this level of all the items of $\mathcal A$, we group the items of $\mathcal A$ by canonical node with a bucket sort, and we apply Lemma~\ref{lem:dom} at every node $w$ of this level. In this way, we never store more than $O(N)$ items at the same time.

\begin{lemma}\label{lem:aJ}
We can compute the value in Equation~\eqref{eq:joinA} in $O(n^2\log^4 n)$ time and $O(n^2)$ space.
\end{lemma}

\begin{proof}
Let $v$ be a node with $m$ points. The sets $\mathcal A$ and $\mathcal B$ have $N=O(nm)$ items. For a fixed $p$, we compute $\sigma_L(q,p)$ for all $q\in L$ with one scan of $L$. For a fixed $s$, we compute $\tau_R(r,s)$ for all $r\in R$ with one scan of $R$. Hence all the values $\kappa(p,q)$ and $\mu(r,s)$ take $O(nm)$ time. Sorting $\mathcal B$ takes $O(N\log N)$ time. Consider one level of $\mathcal S$. The sets $\mathcal B_w$ of the nodes $w$ of this level are pairwise disjoint, and every item of $\mathcal A$ is in at most two sets $\mathcal A_w$ of this level. Hence the sum of $|\mathcal A_w|+|\mathcal B_w|$ over the nodes $w$ of this level is at most $3N$, and Lemma~\ref{lem:dom} with $d=1$ takes $O(N\log^2 N)$ time and $O(N)$ space for this level. Since $\mathcal S$ has $O(\log N)$ levels, the quadruples with $p_y<s_y$ take $O(N\log^3 N)=O(nm\log^3 n)$ time and $O(nm)$ space. The quadruples with $p_y>s_y$ take $O(nm+m^2+n)$ time, as in Lemma~\ref{lem:eJ}. The sum over all nodes of $\Tr$ is $O(n^2\log^4 n)$.
\end{proof}

\begin{theorem}\label{thm:area}
\textsf{MaxAreaRCH} can be solved in $O(n^2\log^4 n)$ time and $O(n^2)$ space.
\end{theorem}

\begin{proof}
By Lemmas~\ref{lem:aT} and~\ref{lem:aJ}, we compute $C$, $T$, $T'$ and the value in Equation~\eqref{eq:joinA}, for $P$ and for its reflection, in $O(n^2\log^4 n)$ time and $O(n^2)$ space. Theorem~\ref{thm:reduction} gives the optimum. We report an optimal subset as in Section~\ref{sec:report}, because Lemmas~\ref{lem:lines} and~\ref{lem:dom} also report the lines and the items that attain the maxima.
\end{proof}

\begin{remark}\label{rem:blocks}
If we want to avoid convex hulls in three dimensions, then there is a simpler method that computes the value in Equation~\eqref{eq:joinA} in $O(n^{5/2}\sqrt{\log n})$ time. We describe it briefly here, and we give the details in Appendix~\ref{app:blocks}. We partition $P$ into blocks of $k$ consecutive points in the $x$-order. For a fixed pair $p,s$ with $p_y<s_y$, let $c=s_y-p_y$. Then the value in Equation~\eqref{eq:joinA} is $(T'(p,q)-q_xc)+(T(r,s)+r_xc)$. Hence we can choose $q$ and $r$ independently, except that no point of $P$ with $y$-coordinate between $p_y$ and $s_y$ can be between them in the $x$-order. We process the blocks from left to right. For every pair $p,s$, we keep the best value of the first term over the points $q$ after the last such point. For a fixed $p$ and a fixed block, the values for all $s$ are maxima of lines in $s_y$ over sets that grow when $s_y$ decreases. Hence Lemma~\ref{lem:lines} gives them in $O(n\log n)$ time. For each pair $q,r$ in the same block, we use one scan of $P$ in $y$-order. The total time is $O((n^3\log n)/k+n^2k)$, and we choose $k=\lceil\sqrt{n\log n}\rceil$.
\end{remark}

\section{Concluding remarks}\label{sec:concl}

We showed that cubic time is not necessary for \textsf{MaxWeightRCH}, \textsf{MaxEmptyRCH} and \textsf{MaxAreaRCH}. Our algorithms use the dynamic programming of~\cite{GA21}. The new ingredient is the divide-and-conquer on the $x$-order, together with Observation~\ref{obs:rank}: inside two consecutive groups of points, the weights and the emptiness conditions depend on a point outside the groups only through the rank of its $y$-coordinate.

\appendix
\section{The block method of Remark~\ref{rem:blocks}}\label{app:blocks}

In this appendix, we give the details of the method of Remark~\ref{rem:blocks}. It computes the maximum of the value in Equation~\eqref{eq:joinA} over the 4-separators with $p_y<s_y$. The 4-separators with $p_y>s_y$ have $J=\emptyset$, and we handle them as in Section~\ref{sec:eJ}.

Consider a 4-separator $(p,q,r,s)$ with $p_y<s_y$, and let $c=s_y-p_y$. Recall that $p\preceq q$, $s_y<q_y$, $r\preceq s$ and $r_y<p_y$. Since $\Area(J)=(r_x-q_x)c$, the value in Equation~\eqref{eq:joinA} is
\[
\bigl(T'(p,q)-q_xc\bigr)+\bigl(T(r,s)+r_xc\bigr).
\]
For the pair $(p,s)$, we call the first term the \emph{left term} of $q$, and the second term the \emph{right term} of $r$. We also say that a point $t\in P$ is an \emph{obstacle} for $(p,s)$ if $p_y<t_y<s_y$. Then $\Phi(J)$ holds if and only if no obstacle $t$ satisfies $q_x<t_x<r_x$.

We partition $P$ into blocks of $k$ consecutive points in the $x$-order, and we consider two cases.

\paragraph{The points $q$ and $r$ are in different blocks.} We process the blocks from left to right. For every pair $(p,s)$ with $p_y<s_y$, we keep a value $H(p,s)$ with the following invariant. When we reach a block $I$, $H(p,s)$ is the maximum of the left terms of the points $q$ in the blocks before $I$ such that $p\preceq q$, $s_y<q_y$, and no obstacle for $(p,s)$ lies between $q$ and $I$ in the $x$-order. Before the first block, $H(p,s)=-\infty$. When we reach a block $I$, we do the following two steps for every pair $(p,s)$ with $p_y<s_y$.
\begin{enumerate}[leftmargin=*]
\item Let $R_I(p,s)$ be the maximum of the right terms of the points $r\in I$ such that $r\preceq s$, $r_y<p_y$, and no obstacle for $(p,s)$ in $I$ lies to the left of $r$. We update the answer with $H(p,s)+R_I(p,s)$.
\item Let $L_I(p,s)$ be the maximum of the left terms of the points $q\in I$ such that $p\preceq q$, $s_y<q_y$, and no obstacle for $(p,s)$ in $I$ lies to the right of $q$. If $I$ contains an obstacle for $(p,s)$, then we set $H(p,s)\leftarrow L_I(p,s)$. Otherwise, we set $H(p,s)\leftarrow\max\{H(p,s),L_I(p,s)\}$.
\end{enumerate}
These steps are correct for the following reason. Let $q$ be a point in a block before $I$, and let $r\in I$. Then $\Phi(J)$ holds if and only if no obstacle lies between $q$ and the beginning of $I$, and no obstacle lies between the beginning of $I$ and $r$. Step~1 combines exactly these pairs $q,r$. In Step~2, if $I$ contains an obstacle, then every point $q$ before this obstacle has an obstacle to its right before the next blocks. Hence only the points $q\in I$ after the last obstacle of $I$ remain, and the invariant holds for the next block.

Now we compute the values $L_I(p,s)$ and $R_I(p,s)$ of a block $I$. For $q\in I$ and $p\in P$, let $\sigma_I(q,p)$ be the smallest $y$-coordinate of a point $t\in I$ with $q_x<t_x$ and $p_y<t_y$, or $\infty$ if there is no such point. This is the threshold $\sigma_L$ of Section~\ref{sec:eJ}, with $L$ replaced by $I$. Then a point $q\in I$ counts in $L_I(p,s)$ if and only if $p\preceq q$ and $s_y<\min\{q_y,\sigma_I(q,p)\}$. Fix $p$. We compute $\sigma_I(q,p)$ for all $q\in I$ with one scan of $I$ from right to left, in $O(k)$ time. The left term of $q$ is a linear function of $s_y$, namely $T'(p,q)-q_x(s_y-p_y)$. We visit the points $s$ with $p_y<s_y$ in decreasing $y$-coordinate. We use a line set of Lemma~\ref{lem:lines}, whose query values are the $y$-coordinates of the points of $P$. When $s_y$ becomes smaller than $\min\{q_y,\sigma_I(q,p)\}$, we insert the line of $q$. Then $L_I(p,s)$ is the result of the query at $s_y$. Hence the values $L_I(p,s)$ for a fixed $p$ take $O((n+k)\log n)$ time.

In the same way, for $r\in I$ and $s\in P$, let $\tau_I(r,s)$ be the largest $y$-coordinate of a point $t\in I$ with $t_x<r_x$ and $t_y<s_y$, or $-\infty$ if there is no such point. Then a point $r\in I$ counts in $R_I(p,s)$ if and only if $r\preceq s$ and $\max\{r_y,\tau_I(r,s)\}<p_y$. Fix $s$. The right term of $r$ is a linear function of $p_y$, namely $T(r,s)+r_x(s_y-p_y)$. We visit the points $p$ with $p_y<s_y$ in increasing $y$-coordinate, and we insert the line of $r$ when $p_y$ becomes larger than $\max\{r_y,\tau_I(r,s)\}$. Hence the values $R_I(p,s)$ for a fixed $s$ take $O((n+k)\log n)$ time.

Finally, $I$ contains an obstacle for $(p,s)$ if and only if $s_y$ is larger than the smallest $y$-coordinate of a point of $I$ above the line $y=p_y$. For a fixed $p$, we compute this $y$-coordinate in $O(k)$ time, and then we decide for every $s$ in $O(1)$ time. Hence each block takes $O(n(n+k)\log n)=O(n^2\log n)$ time. There are $O(n/k)$ blocks, so this case takes $O((n^3\log n)/k)$ time. The values $H(p,s)$, $L_I(p,s)$ and $R_I(p,s)$ use $O(n^2)$ space.

\paragraph{The points $q$ and $r$ are in the same block.} There are $O(nk)$ pairs $q,r$ in the same block with $q_x<r_x$. Fix such a pair, and let $b=r_x-q_x$. Then the value in Equation~\eqref{eq:joinA} is
\[
\bigl(T'(p,q)-bp_y\bigr)+\bigl(T(r,s)+bs_y\bigr).
\]
We visit the points of $P$ in increasing $y$-coordinate, and we keep a value $M$, which is initially $-\infty$. When we reach a new point $t$, we do the following:
\begin{itemize}[leftmargin=*]
\item If $q_x<t_x<r_x$, then we set $M\leftarrow-\infty$.
\item If $r\preceq t$, $t_y<q_y$ and $M>-\infty$, then $t$ plays the role of $s$, and we update the answer with $M+T(r,t)+bt_y$.
\item If $t\preceq q$ and $r_y<t_y$, then $t$ plays the role of $p$, and we set $M\leftarrow\max\{M,T'(t,q)-bt_y\}$.
\end{itemize}
The reset in the first item is exactly the condition $\Phi(J)$. Indeed, a point $t$ with $q_x<t_x<r_x$ lies in $J$ if and only if $p_y<t_y<s_y$, that is, if and only if we reach $t$ after $p$ and before $s$. Note that $p$ and $s$ are not such points, because $p_x\le q_x$ and $r_x\le s_x$. Each pair $q,r$ takes $O(n)$ time, so this case takes $O(n^2k)$ time.

The total time is $O((n^3\log n)/k+n^2k)$. For $k=\lceil\sqrt{n\log n}\,\rceil$, this is $O(n^{5/2}\sqrt{\log n})$ time.

\medskip
\small

\noindent{\bf Acknowledgements:} Luis H. Herrera is partially supported by the Initiation in Research Projects Competition, year 2026, code PII26-02, Universidad Tecnol\'ogica Metropolitana, Chile. Pablo P\'erez-Lantero is partially supported by project DICYT 042632PL\_REG, Vicerrector\'ia de Investigaci\'on, Desarrollo e Innovaci\'on USACH (Chile). Carlos Seara is partially supported by project PID2023-150725NB-I00, funded by MICIU/AEI/10.13039/501100011033 of the Spanish Ministry of Science and Innovation, and by SGR 2023 (2021SGR00266) of Generalitat de Catalunya.

\medskip

\noindent{\bf AI use statement:} The results were developed through interactions between the authors and Gilberto (a.k.a. ChatGPT) and Claudia (a.k.a. Claude). The paper was written by the authors with assistance from these LLMs.

\end{document}